\documentclass[12pt, reqno]{article}
\usepackage{authblk}
\usepackage[margin=1in]{geometry}
\RequirePackage{amsthm,amsmath,amsfonts,amssymb}
\usepackage{array}
\RequirePackage{natbib}
\RequirePackage[colorlinks,citecolor=blue,urlcolor=blue]{hyperref}
\usepackage{booktabs,longtable}
\usepackage{tabularx}
\usepackage{multirow}
\usepackage{threeparttable}
\usepackage{graphicx}
\graphicspath{{./}{figures/}{../figures/}}
\usepackage{xcolor}
\usepackage{soul}
\usepackage{epstopdf}
\usepackage[inline]{enumitem}
\usepackage{bm}
\usepackage[ruled, lined]{algorithm2e}
\usepackage{setspace}
\usepackage{tikz}
\usetikzlibrary{arrows.meta,positioning,calc,decorations.pathreplacing}

\newcommand{\bX}{\bm{X}}

\newtheorem{theorem}{Theorem}

\allowdisplaybreaks
\title{Adaptive $K$-Nearest-Neighbor Multiple Imputation with Bayesian Relevance Learning}

\author[1]{Haoyang Yi}

\author[2,3,4]{Timothy J.\ Hohman}

\author[2,3,4]{Angela L.\ Jefferson}

\author[1,5,6,*]{Qingxia Chen}

\author[1,3,4,*]{Panpan Zhang}

\affil[1]{Department of Biostatistics, Vanderbilt Health, Nashville, TN, USA}

\affil[2]{Department of Neurology, Vanderbilt Health, Nashville, TN, USA}

\affil[3]{Vanderbilt Memory \& Alzheimer's Center, Nashville, TN, USA}

\affil[4]{Vanderbilt Alzheimer's Disease Research Center, Nashville, TN, USA}
	
\affil[5]{Department of Biomedical Informatics, Vanderbilt Health, Nashville, TN, USA}
	
\affil[6]{Department of Ophthalmology \& Visual Sciences, Vanderbilt 
Health, Nashville, TN, USA}

\affil[*]{Correspondence: \href{mailto:cindy.chen@vumc.org}{Qingxia 
Chen}, \href{mailto:panpan.zhang@vumc.org}{Panpan 
Zhang}}

\begin{document}
	
\maketitle
	
\begin{abstract}
Missing covariates are common in biomedical research, where
high-dimensional auxiliary information may be available to support
imputation for downstream regression analyses. We propose adaptive $k$-nearest-neighbor multiple imputation
(akNNMI), a two-stage framework that combines Bayesian relevance
learning with nonparametric imputation. A spike-and-slab model evaluates the relevance of candidate predictors,
including high-dimensional auxiliary variables, for predicting
the incomplete covariate. Posterior relevance weights are used to construct adaptive nearest-neighbor distances, with
neighborhood size selected by cross-validation. Pointwise consistency of the associated estimator is established under
regularity conditions. Extensive simulations evaluate akNNMI
across varying missingness mechanisms, auxiliary dimensions,
and missing proportions, with comparisons against traditional and modern imputation methods. The proposed method demonstrates strong
variable-selection, estimation, and inferential performance
across the examined settings. We also apply akNNMI to the
Vanderbilt Memory and Aging Project to investigate the association
between the cerebrospinal fluid A$\beta$42/A$\beta$40 ratio
and memory performance, using high-dimensional plasma proteomic
measurements as auxiliary information. Method implementation and reproducible code are available in the \texttt{aknnMI} R package.

\bigskip


\end{abstract}

\doublespacing

\section{Introduction}
\label{sec:intro}

Cerebrospinal fluid (CSF) biomarkers play an important role in the
in vivo characterization of Alzheimer disease (AD) pathology. In
particular, the CSF amyloid-$\beta$42/amyloid-$\beta$40
(A$\beta$42/A$\beta$40) ratio has shown greater concordance with
amyloid positron emission tomography (PET) and better discrimination of AD-related amyloid pathology than CSF A$\beta$42 alone \citep{janelidze2016csf}. However, CSF collection requires lumbar
puncture, which may limit participation because of clinical
eligibility, participant willingness, and procedural burden
\citep{shaw2018appropriate}. Consequently, even deeply phenotyped
observational cohorts may obtain CSF measurements for only a subset
of enrolled participants, which creates a consequential missing-data
problem when a CSF biomarker is itself the scientific predictor of
interest.

The motivating application of this paper arises from the Vanderbilt Memory and Aging Project (VMAP), a deeply phenotyped cohort designed to study vascular health, brain aging, and cognitive impairment
\citep{moore2021lower}. We consider the association between the CSF
A$\beta$42/A$\beta$40 ratio and episodic memory. In the current
analytic sample, the CSF ratio is missing for approximately 55\% of
participants. A complete-case analysis based on CSF availability
would therefore exclude more than half of the sample and leave a
comparatively small number of observed CSF measurements from which to
estimate the biomarker--cognition association.

At the same time, VMAP includes measurements of more than $2{,}400$
plasma proteins. These proteins are not covariates of primary
scientific interest in the substantive memory model. Instead, they
constitute a rich set of candidate auxiliary variables for imputing
the incomplete CSF biomarker. Large-scale plasma proteomic studies
have identified circulating proteins and biological pathways
associated with dementia risk and AD-related phenotypes
\citep{walker2021plasma, jiang2022plasma}. Plasma proteomic profiles
may therefore contain information related, directly or indirectly, to inter-individual variation in CSF amyloid. We do not assume that every measured protein is informative or that any individual protein serves as an adequate surrogate for CSF amyloid. Instead, the statistical goal is to identify which components of the high-dimensional proteomic profile provide useful information about the incomplete CSF predictor.

This application illustrates a broader missing data problem in modern
biomedical research. When a scientific predictor is incompletely
observed, variables not included in the downstream analysis model may
nevertheless improve its imputation. In particular, auxiliary
variables associated with the incomplete predictor, the analysis
outcome, or the missingness process can enrich the information on
which imputation is conditioned~\citep{collins2001comparison, white2011multiple}. Including these auxiliary variables in the analysis may improve estimation precision. In the VMAP application, however, the number of candidate proteomic measurements greatly exceeds the sample size. Moreover, many proteins may be weakly informative, redundant, or highly correlated. Thus, the same auxiliary information that may improve imputation also creates a high-dimensional estimation problem.

Missingness in a predictor is not solely a prediction problem. The ultimate goal is valid estimation and uncertainty quantification for the downstream association involving that predictor. Under suitable missing at random (MAR) conditions, multiple imputation (MI) provides a general framework, where multiple values are generated for each missing observation, completed data are analyzed separately, and the resulting estimates are combined to account for imputation uncertainty
\citep{rubin1976inference, rubin1987multiple, little2019statistical, zhang2026bias}. However, the inclusive use of auxiliary variables becomes difficult when hundreds or thousands of candidates are present. Directly including all candidates in a conventional conditional regression model can lead to unstable or poor estimation performance, infeasible model fit, and increased computational burden~\citep{hardt2012auxiliary, zhao2016multiple}.

Existing approaches partially address components of this problem but
do not fully resolve it. Multiple imputation by chained equations (MICE) is flexible and widely used, but its conventional models may be difficult or impossible to fit when the number of candidate predictors approaches or exceeds the number of complete observations
\citep{vanbuuren2011mice, white2011multiple}. Regularized-regression MI methods can stabilize high-dimensional conditional models and perform variable selection before or during imputation \citep{zhao2016multiple, deng2016multiple}. However, these methods generate missing values from a prespecified regression model, so performance may deteriorate when the true relationship between the incomplete variable and its predictors involves nonlinearities, interactions, or other features not captured by the assumed model. Nonparametric procedures, such as random forest (RF) imputation, provide greater functional flexibility and can accommodate mixed variable types \citep{stekhoven2012missforest}. Standard implementations, however, are not specifically designed to represent and propagate posterior
uncertainty about target-specific feature relevance through multiple imputation.

The $k$-nearest-neighbor (kNN) approach provides a complementary
local strategy for imputation. Rather than imposing a global
regression form, kNN imputes an incomplete value by borrowing
information from the $k$ observed donors with the most similar
predictor profiles. It can accommodate continuous and categorical
predictors through standard distance measures, such as Euclidean,
Manhattan, or Hamming distance, and can extend to mixed predictor
types using a Gower-type distance~\citep{gower1971general}.
Standard kNN imputation, however, becomes increasingly vulnerable
to irrelevant or weakly informative predictors as dimensionality
increases, because these variables can distort the definition
of similarity and degrade the quality of the selected neighborhood. Weighted or variable-selected kNN methods have shown that leveraging informative auxiliary variables can improve imputation in high-dimensional settings~\citep{tutz2015improved}. While these methods were developed as single-imputation procedures, \citet{faisal2021multiple} extended weighted kNN to high-dimensional multiple imputation, with auxiliary variable contributions determined primarily by pairwise correlations with the incomplete target. Such marginal weighting does not explicitly account for joint predictor relevance or redundancy among correlated auxiliary variables, nor does it represent uncertainty in the learned relevance structure.

To address these limitations, we propose a two-stage adaptive
$k$-nearest-neighbor multiple imputation framework (akNNMI) that
separates relevance learning from imputation. In the first stage, a
target-specific Bayesian working model with spike-and-slab priors
learns the joint relevance of candidate auxiliary variables that are associated with the incomplete variable and
the missing mechanism ~\citep{george1993variable}. In the second stage, this posterior relevance information defines an adaptive distance metric for kNN imputation, rather than being used to generate the missing values directly. Allowing the relevance-weighted neighborhood to vary across posterior draws propagates uncertainty in auxiliary variable relevance directly into the multiple imputations.

This work makes four main contributions. First, we develop an akNNMI framework that combines joint relevance learning among candidate auxiliary variables with local nonparametric imputation, while propagating uncertainty in the learned relevance structure across imputations. Second, we establish pointwise consistency of the proposed adaptive weighted kNN estimator. Third, we characterize the finite-sample performance of the method through extensive simulations that assess both imputation accuracy and downstream inferential performance, and demonstrate its practical use in VMAP by leveraging high-dimensional plasma proteomics to impute a CSF biomarker with substantial missingness. Finally, we provide an open-source R package, \texttt{aknnMI}, on \href{https://github.com/hyi414/aknnMI}{GitHub} for implementing the proposed method and facilitating its use in broader applications.

The remainder of the paper is organized as follows. Section~\ref{sec:method} introduces the Bayesian relevance-learning and adaptive kNN imputation procedures, together with the theoretical properties. Section~\ref{sec:sim} compares akNNMI with competing methods in terms of variable selection, imputation accuracy, estimation, and inference across different missingness
mechanisms, auxiliary dimensions, and missing proportions. Section~\ref{sec:app} applies akNNMI to VMAP to examine the association between a partially observed CSF biomarker and memory performance, using plasma proteomics to inform imputation. Section~\ref{sec:dis} discusses the main findings, limitations,
and future research directions.

\section{Method}
\label{sec:method}

\subsection{Notations and Overview}
\label{sec:overview}

We propose an adaptive MI framework with focus on missing covariates 
Consider a dataset consisting of $n$ participants. For subject
$i \in \{1, \ldots, n\}$, let $X_{pi}$ denote the $p$th covariate,
$p \in \{1, \ldots, P\}$, and define the missingness indicator
$R_{pi}=1$ if $X_{pi}$ is observed and $R_{pi} = 0$ otherwise.
Denote $\bX_i = (X_{1i}, \ldots, X_{Pi})$ and $\bX_{-p,i}$
as the vector $\bX_i$ with its $p$th element removed. Let $Y_i$ 
denote the observed outcome.

For a partially observed variable $X_p$, let
$\bm{V}_i^{(p)} = (V_{1i}^{(p)}, \ldots, V_{Q_pi}^{(p)})^\top$
denote the candidate predictor vector used to support its imputation. The candidate predictors may include the outcome, other observed covariates, and auxiliary variables that are not part of the analysis model but possibly contain information about $X_p$. In modern biomedical applications, $Q_p$ may be comparable to or substantially exceed the sample size. Although such auxiliary information can improve imputation, directly incorporating a large number of candidate predictors into a conventional conditional imputation model may lead to unstable estimation, increased computational burden, or failure of
model fitting.

To address this challenge, we propose adaptive $k$-nearest-neighbor multiple imputation (akNNMI), which is a two-stage framework that separates relevance learning from nearest-neighbor-based multiple imputation. In the first stage, a target-specific working regression model relates $X_p$ to $\bm{V}^{(p)}$, with spike-and-slab priors used to learn the posterior relevance of the candidate predictors. Posterior inclusion indicators and regression coefficients in the working model are then used to construct feature weights that quantify their relative contributions to the imputation.

In the second stage, these posterior feature weights define an
adaptive distance for kNN imputation. The neighborhood size is 
selected by cross-validation, and the imputation procedure is 
repeated across posterior draws so that uncertainty in relevance 
learning is propagated to the completed datasets for the downstream 
analysis, where inference is combined using Rubin's rules 
\citep{rubin1987multiple}. 

\subsection{Bayesian Relevance Learning}
\label{sec:relavance_learning}

We assess predictor relevance by modeling the conditional
relationship between the incomplete covariate $X_p$ and its
candidate predictors, including the outcome, other observed
covariates, and auxiliary variables. For a continuous target,
we adopt the working regression model
\begin{equation}
\label{eq:lmeXp}
X_{pi} = \alpha_p + \bm{V}_i^{(p)\top}\bm{\gamma}_p +
\varepsilon_{pi},
\end{equation}
where $\bm{V}_i^{(p)}$ denotes the candidate predictor vector, 
$\bm{\gamma}_p$ contains the regression coefficients, and the errors 
are independently distributed as $\varepsilon_{pi} \sim 
\mathcal{N}(0, \sigma_p^2)$. The working model is fitted using 
subjects with observed values of $X_p$ and is used for relevance 
learning, not to generate imputations directly.

To learn predictor relevance, we impose a spike-and-slab prior on
the regression coefficients. For each candidate predictor
$q \in \{1, \ldots, Q_p\}$, let $z_{pq} \in \{0, 1\}$ denote its inclusion indicator and specify
\[
\gamma_{pq} \mid z_{pq} \sim (1 - z_{pq}) \delta_0 + z_{pq} \mathcal{N}(0, \tau_p^2), \qquad z_{pq}\sim\operatorname{Bernoulli}(\theta_{pq}),
\]
where $\delta_0$ denotes a point mass at zero, $\tau_p^2$ is the
slab variance, and $\theta_{pq}$ is the prior inclusion probability. Posterior inclusion probabilities summarize evidence for predictor inclusion, while the regression coefficients describe the direction and magnitude of the corresponding conditional associations. Posterior computation uses Gibbs sampling within the Bayesian spike-and-slab framework
\citep{george1993variable, ishwaran2005spike}. The prior specifications and sampling steps are provided in Appendix~\ref{app:aknnmi_prior}.

For binary or ordinal targets, the Gaussian working model is replaced 
by an appropriate binary or ordinal regression model. The same 
variable-selection principle applies, while the likelihood and 
posterior sampling steps are adapted accordingly.  

\subsection{Adaptive kNN Multiple Imputation}
\label{sec:adaptive_knn_mi}

The second stage uses posterior relevance information from
Section~\ref{sec:relavance_learning} to define an adaptive distance for kNN imputation. This distance identifies similar observed donors for each missing value. The number of neighbors is selected by cross-validation, and the imputation rule is applied across posterior draws to reflect uncertainty in predictor relevance.

After discarding burn-in, let $\{\bm{z}_p^{(m)}, \bm{\gamma}_p^{(m)}\}_{m = 1}^{M}$ denote the posterior draws used to construct~$M$ completed datasets, where $\bm{z}_p^{(m)}$ collects the inclusion indicators. For the $m$th draw, define the feature relevance weight and its normalized version as
\[
w_{pq}^{(m)} = z_{pq}^{(m)}|\gamma_{pq}^{(m)}| \qquad \text{and} \qquad
\tilde{w}_{pq}^{(m)} = \frac{w_{pq}^{(m)}} {\sum_{q'=1}^{Q_p }w_{pq'}^{(m)}},
\]
respectively, provided that the denominator is positive. These normalized weights determine each predictor's contribution to the distance calculation, which is defined below. Predictor candidates with larger weights have greater influence on the comparison between subjects.

Let $\mathcal{D}_p=\{i':R_{pi'}=1\}$ denote the observed donor set. For a target subject $i$ with $R_{pi}=0$ and donor
$i' \in \mathcal{D}_p$, define
\begin{equation}
\label{eq:Delta}
\Delta^{(m)}(i, i') = \sum_{q = 1}^{Q_p} \tilde{w}_{pq}^{(m)}
\operatorname{dist}_q \left(V_{qi}^{(p)}, V_{qi'}^{(p)}\right),
\end{equation}
where $V_{qi}^{(p)}$ is the $q$th component of $\bm{V}_i^{(p)}$, and $\operatorname{dist}_q(\cdot, \cdot)$ is specified according to the predictor type and application. Common choices include Euclidean or Manhattan distance for continuous predictors and simple matching for categorical predictors. When continuous and categorical predictors are mixed, Gower distance provides one possible implementation
\citep{gower1971general,kowarik2016vim}.

The $k$ nearest observed donors form $\mathcal{N}_{m,k}(i)$. For $i'\in\mathcal{N}_{m,k}(i)$, define the normalized inverse-distance weight
\begin{equation}
\label{eq:kappa}
\kappa^{(m)}(i, i') = \frac{\{\Delta^{(m)}(i, i') + \epsilon\}^{-1}}{\sum_{u \in \mathcal{N}_{m, k}(i)} \{\Delta^{(m)}(i, u) + \epsilon\}^{-1}},
\end{equation}
where $\epsilon \ge 0$ is a minimal constant that prevents invalidity or numerical instability when the denominator is $0$ or close to $0$. However, by default, we set $\epsilon = 0$. The resulting donor weights are nonnegative and sum to $1$ within $\mathcal{N}_{m, k}(i)$.

For a continuous target, the missing value is replaced by the weighted donor average given by
\[
\widehat{X}_{pi}^{(m)} = \sum_{i' \in \mathcal{N}_{m, k}(i)}
\kappa^{(m)}(i, i')X_{pi'}.
\]
For a categorical target, define the local probability of category
$c$ as
\[
\widehat{\pi}_{pi}^{(m)}(c) = \sum_{i' \in \mathcal{N}_{m, k}(i)}
\kappa^{(m)}(i, i')\mathbf{1}(X_{pi'} = c),
\]
where $\mathbf{1}(\cdot)$ is the indicator function. The missing
category is then sampled using these probabilities.

The neighborhood size $k$ is selected by $L$-fold cross-validation
over a prespecified candidate set $\mathcal{K}$. The observed donor set $\mathcal{D}_p$ is partitioned into validation folds
$\mathcal{D}_{p, \ell}^{\mathrm{val}}$, $\ell = 1, \ldots, L$, with the same partition used for every candidate $k$. In fold $\ell$, the target values in $\mathcal{D}_{p, \ell}^{\mathrm{val}}$ are temporarily masked, and the corresponding subjects are excluded from the training donor set
$\mathcal{D}_p \setminus \mathcal{D}_{p,\ell}^{\mathrm{val}}$.

The relevance-learning model is refitted using the training donors, and the resulting posterior feature weights are used to predict the masked target values. Let $M_{\mathrm{CV}}$ denote the number of posterior draws used within each validation fold. The posterior-averaged validation loss is
\[
\operatorname{Loss}_{\ell}(k) = \frac{1}{M_{\mathrm{CV}}}
\sum_{m = 1}^{M_{\mathrm{CV}}}\operatorname{Loss}_{\ell}^{(m)}(k).
\]
For continuous targets, the loss is the mean squared error of the
weighted donor averages. For categorical targets, cross-entropy is
evaluated using the estimated category probabilities. The selected neighborhood size is
\[
k_{\mathrm{opt}} =
\arg\min_{k \in \mathcal{K}} \frac{1}{L} \sum_{\ell = 1}^{L}\operatorname{Loss}_{\ell}(k).
\]
The number of draws used for cross-validation, $M_{\mathrm{CV}}$,
need not equal the number of completed datasets, $M$.

After selecting $k_{\mathrm{opt}}$, the relevance-learning model is fitted using all observed target values. The imputation rule is then applied with $k = k_{\mathrm{opt}}$ across the $M$ retained posterior draws, creating $M$ completed datasets. These repetitions reflect uncertainty in the learned predictor relevance. Each completed dataset is analyzed using the primary analysis model, and the parameter estimates and variance estimates are combined using Rubin's rules \citep{rubin1987multiple}. 

\subsection{Theoretical Properties}
\label{sec:theory}

The theoretical development examines the adaptive distance and the resulting local estimators. First, under regularity conditions, we show that convergence of the posterior feature weights
yields uniform convergence of the adaptive distance to a fixed metric on the active predictor subspace. With local donor support and suitable neighborhood sizes, the selected donor neighborhoods localize around the target predictor profile under this limiting metric. Second, under the MAR assumption and additional conditions on the donor weights and residual dependence, we establish pointwise
consistency of the adaptive inverse-distance-weighted estimator for the conditional mean of a continuous target. Applying the same argument to category indicators yields consistency of the estimated conditional category probabilities. The proofs build on classical local-averaging and nearest-neighbor consistency arguments~\citep{stone1977consistent,devroye1994strong}.

Throughout this section, we fix a partially observed variable $X_p$ and a target subject $i$ with $R_{pi} = 0$. Let $\bm{v}_{i0}$ denote the observed realization of the predictor vector $\bm{V}_i^{(p)}$. Since the analysis is pointwise for a fixed subject and predictor profile, we suppress the subject index~$i$, and write $\bm{v}_0 = \bm{v}_{i0}$ for simplicity. Let $\mathcal{D}_p = \{i': R_{pi'} = 1\}$ denote the donor set, with size $n_p = |\mathcal{D}_p|$.

\begin{theorem}
\label{thm:adaptive_localization}
Suppose that the auxiliary--missing pairs
$\{\bm{V}_i^{(p)}, R_{pi}\}_{i=1}^n$ are independent and identically distributed, that $\bm{V}_i^{(p)}$ is observed for all subjects, and that the candidate auxiliary variable dimension $Q_p$ is fixed. For each fixed $m$, suppose $\tilde{\bm{w}}_p^{(m)} \xrightarrow{P} \bm{w}_p^\ast$, where $\bm{w}_p^\ast$ is a deterministic nonnegative vector satisfying $\sum_{q = 1}^{Q_p} w_{pq}^\ast = 1$. Define $\mathcal{A}_p = \{q \in \{1, \ldots, Q_p\}: w_{pq}^\ast > 0\}$. For each $q$, suppose that the distance $\operatorname{dist}_q(\cdot, \cdot)$ in Equation~\eqref{eq:Delta} is a bounded metric on its corresponding space. Define the limiting distance as $d_p^\ast(\bm{v}, \bm{v}')
= \sum_{q \in \mathcal{A}_p} w_{pq}^\ast \operatorname{dist}_q(v_q,v_q')$.

Let $\Delta^{(m)}(\bm{v},\bm{v}')$ denote the adaptive distance in Equation~\eqref{eq:Delta}, evaluated at predictor profiles $\bm{v}$ and $\bm{v}'$. Then, for each fixed $m$, we have
\[
\sup_{\bm{v}, \bm{v}'} \left|\Delta^{(m)}(\bm{v}, \bm{v}') - d_p^\ast(\bm{v},\bm{v}')\right| \xrightarrow{P} 0.
\]

Furthermore, suppose that observed donors are close to the target profile in the active predictor space; that is, for every $r > 0$, 
\[
\Pr\left\{R_p = 1, d_p^\ast \left(\bm{V}_{\mathcal{A}_p}^{(p)}, \bm{v}_{0,\mathcal{A}_p}\right) < r\right\} > 0.
\]
Let $k_n$ be a positive, integer-valued variable satisfying $k_n / n_p \xrightarrow{P} 0$. If
$\mathcal{N}_{m, k_n}(i)$ denotes the $k_n$ nearest observed donors to subject $i$ under $\Delta^{(m)}$, then, for each fixed $m$, we have
\[
\max_{i' \in \mathcal{N}_{m, k_n}(i)}
d_p^\ast\left(\bm{V}_{i', \mathcal{A}_p}^{(p)},
\bm{v}_{0,\mathcal{A}_p}\right) \xrightarrow{P} 0.
\]
\end{theorem}

\begin{theorem}
\label{thm:adaptive_knn} For a continuous target
variable $X_p$, let $\mu_p(\bm{v}) = \mathbb{E}(
X_p \mid \bm{V}^{(p)} = \bm{v})$ denote the conditional mean function, and define the donor residual as $e_{pi'} = X_{pi'}
- \mu_p(\bm{V}_{i'}^{(p)})$ Suppose that the conditions of Theorem~\ref{thm:adaptive_localization} and the additional conditions (A1)--(A4) in the Supplementary Materials all hold. Then, $\widehat{\mu}_{p, n}^{(m)}(\bm{v}_0) =
\sum_{i' \in \mathcal{N}_{m,k_n}(i)}\kappa^{(m)}(i,i')X_{pi'}$ satisfies $\widehat{\mu}_{p,n}^{(m)}(\bm{v}_0) \xrightarrow{P}
\mu_p(\bm{v}_0)$ for each fixed $m$.
\end{theorem}

We would like to point out that, for a categorical target, the same 
argument applies to the indicator for each category. Under analogous 
local regularity and residual stability conditions, the weighted 
proportion of neighboring donors belonging to a given category 
converges in probability to the true conditional probability of that 
category at the target predictor profile. Because these category 
indicators are bounded, the corresponding conditional second moment 
requirement is automatically satisfied. Thus, the local categorical 
distribution used for imputation consistently estimates the target 
conditional distribution. The proofs of 
Theorems~\ref{thm:adaptive_localization} and~\ref{thm:adaptive_knn} 
are respectively presented in 
Appendices~\ref{app:proof_adaptive_localization} 
and~\ref{app:proof_adaptive_knn}.

\subsection{Extensions and Remarks}
\label{sec:extension}

Although the methodological development in this paper focuses
on missing covariates, the underlying principles of akNNMI
extend to more general missing-data patterns. When missingness
occurs only in the outcome, complete-case analysis is equivalent
to maximum likelihood analysis under MAR conditional on fully
observed covariates and a correctly specified analysis
model, since observations with missing outcomes contribute no
additional information to the conditional likelihood
\citep{chen2008theory, ibrahim2012missing}. In this setting,
imputation of missing outcomes is not necessary for valid
regression inference. Nevertheless, incorporating informative
auxiliary variables may improve estimation efficiency or
help mitigate bias when outcome missingness is not 
ignorable~\citep{ibrahim2001using}.

When both outcomes and covariates are incomplete, the same
principles of Bayesian relevance learning and adaptive
donor-based imputation can be applied by treating each
incomplete variable in turn as the imputation target.
This strategy can be further extended to accommodate incomplete
auxiliary variables within a chained equations framework
\citep{vanbuuren2011mice}, in which missing values are
iteratively updated conditional on the observed and currently
imputed values of the remaining variables. Although these
more general missing-data patterns can be accommodated by
the underlying framework, their theoretical and empirical
investigations are beyond the scope of the present work.

The \texttt{aknnMI} R package implements the proposed framework
and accommodates some of these more general missing-data patterns, 
continuous and categorical imputation targets, and mixed predictor 
types. Users may customize distance measures, prior specifications,
and computational settings according to the characteristics
of their data. Details of these functionalities, together
with illustrative examples, are provided in the package vignette.

\section{Simulations}
\label{sec:sim}

Reproducible code for data generation, implementation of akNNMI and competing methods, and method diagnostics are available in the R package \texttt{aknnMI}.

\subsection{Simulation Setup and Data Generation}
\label{sec:data_gen}

We conducted a simulation study motivated by the VMAP application
in Section~\ref{sec:app}. We fixed the sample size at $n = 350$
and varied the auxiliary dimension ($Q = 200$, $400$, or $600$),
the proportion of missing observations ($20\%$, $40\%$, or $60\%$),
and the missingness mechanism: missing completely at random (MCAR), missing at random (MAR), or missing not at random (MNAR). For each setting, we conducted $500$ simulation replicates. Each simulated data set contained a continuous outcome $Y$, a partially observed continuous predictor $X$, two fully observed covariates $C_1$ and $C_2$, and $Q$ fully observed auxiliary variables. The primary estimand was the regression coefficient of $X$ in the following linear model:
$$Y_i = \beta_0 + \beta_X X_i + \beta_1 C_{1i}
+ \beta_2 C_{2i} + \varepsilon_{Yi},$$
with $(\beta_0, \beta_X, \beta_1, \beta_2)^\top
=(0.25, 1, 0.45, -0.25)^\top$ and $\varepsilon_{Yi} \sim \mathcal{N}(0,1.75^2)$.

To generate the complete data, we first simulated $C_1$ from a standard normal distribution and $C_2$ from a Bernoulli distribution with success probability $0.5$. The auxiliary variables were generated from a multivariate
normal distribution with a block-correlated covariance structure.
Each block contained $40$ variables, with within- and
between-block correlations of $0.35$ and $0.05$, respectively.
We then generated $X$ from the two covariates, $C_1$ and $C_2$, and five informative auxiliary variables, with an independent normal
error term. These five auxiliaries, drawn from separate
correlation blocks, contributed linear, nonlinear, and
interaction effects to $X$. The inclusion of nonlinear and
interaction effects allowed us to assess imputation performance
when the relationship between $X$ and the auxiliary variables
was not fully described by a linear model. The remaining
auxiliaries did not directly contribute to $X$ but could
be correlated with it through the block covariance structure. Further details of the data generation process, including variable pre-processing, are provided in
Appendix~\ref{app:gen_dat}.

After generating the complete data, we introduced missingness in $X$. Under MCAR,  each observation of $X$ had the same probability of being missing, independently of all the other variables. Under MAR, the missingness probability was determined by a logistic regression model involving the observed outcome $Y$, the two covariates, and the five informative auxiliary variables. Under MNAR, the logistic regression model additionally depended on the unobserved value of $X$. For the MAR and MNAR settings, the intercept of the logistic regression model was calibrated to achieve the target average missingness proportion.

In addition to the primary simulations, we investigated the performance of the imputation under varying degrees of departure from the MAR. This sensitivity analysis focused on $Q = 400$ and $60\%$ missingness. Starting from the primary MNAR setting, we increased the dependence of missingness on the unobserved $X$ and introduced an interaction between $X$ and $Y$ in the missing data generation model. These specifications defined moderate and severe MNAR scenarios, where the MNAR setting in the primary simulations was considered the mild scenario. The details of missingness models and parameter values are provided in Appendix~\ref{app:gen_missing}.

\subsection{Methods and Evaluation}
\label{sec:sim_meth}

We compared the proposed akNNMI with three alternative imputation approaches: MICE lasso-normal, missForest, and standard kNN.
MICE lasso-normal was implemented using the \texttt{mice} package~\citep{vanbuuren2011mice}, with cross-validated lasso for predictor selection followed by posterior predictive imputation from a Bayesian normal linear regression model~\citep{zhao2016multiple,costantini2025high}. In contrast,
missForest is a nonparametric imputation method based on
random forests~\citep{stekhoven2012missforest}. Following
previous studies~\citep{shah2014comparison,golchian2026missing},
we generated~$20$ completed datasets by running missForest
with different random seeds and combined the resulting regression estimates using Rubin's rules. For standard kNN, each missing value of $X$ was replaced by the mean observed value among its $10$ nearest neighbors, identified using Euclidean distance based on the standardized outcome and covariates~\citep{tutz2015improved}. Unlike standard kNN, which identified neighbors using only the outcome and adjusting covariates, akNNMI, MICE lasso-normal, and missForest
incorporated all auxiliary variables as candidate predictors
in their respective relevance-learning or imputation procedures. Full-data and complete-case analyses (CCA) were also included as benchmarks.  

Due to computational constraints, MICE lasso-normal was evaluated only for $Q=200$ and $400$. At $Q = 600$, a single simulation setting could not be completed within seven days using an Apple M4 Pro processor ($14$ CPU cores, $48$ GB memory) with $12$ parallel processes.

For the proposed akNNMI, Bayesian relevance learning was performed using the linear working model involving the outcome, covariates, and all auxiliary variables. Gibbs sampling was conducted for $5{,}000$ iterations, with the first $1{,}500$ discarded as burn-in and thinning set to $5$. An illustrative trace plot from a challenging simulation setting (MAR, $Q=600$, and $60\%$ missingness)
is provided in Figure~\ref{fig:gibbs_traces} of Appendix~\ref{app:diag} for convergence assessment. Posterior draws were used to construct feature-weighted
Manhattan distances~\citep{coletti2020measurement_short}. The neighborhood size was selected by five-fold cross-validation over $\{5, 10, 15, 20, 25\}$, using increments of five to balance the range of candidate neighborhood sizes and computational cost. Validation losses were averaged over $20$ posterior
draws per fold. After selecting the neighborhood size, the relevance-learning model was refitted using all observed values of $X$, and $M = 20$ completed datasets were generated by sampling observed donors according to the inverse-distance weights in Equation~\eqref{eq:kappa}. Prior specifications and posterior sampling followed the default settings described in Appendix~\ref{app:aknnmi_prior}.

To examine the relevance-learning procedure of akNNMI, we assessed its ability to identify the five informative auxiliary variables using the F1 score across the examined simulation settings. For this evaluation, variables with posterior inclusion probabilities (PIPs) exceeding $0.5$ were considered selected, following the convention in Bayesian variable selection~\citep{barbieri2004optimal, menacher2024bayesian}.

For comparisons across methods, we evaluated estimation accuracy, statistical inference, imputation accuracy, and computational burden. Estimation accuracy was assessed using relative bias and relative efficiency, defined as the ratio
of the method-specific mean squared error (MSE) to the full-data MSE. Inferential performance was evaluated using the empirical coverage of nominal $95\%$ confidence intervals and empirical consistency of standard errors, measured by
the ratio of the empirical standard deviation (SD) of regression coefficient estimates across replicates to the mean standard error (SE). Imputation accuracy was assessed using the root mean squared error (RMSE) between imputed and true values of $X$ among subjects with missing observations. Computational burden was measured by elapsed time per imputation run.

\subsection{Simulation Results}
\label{sec:simulation_results}

\begin{figure}[tbp]
\centering
\includegraphics[width=\textwidth]{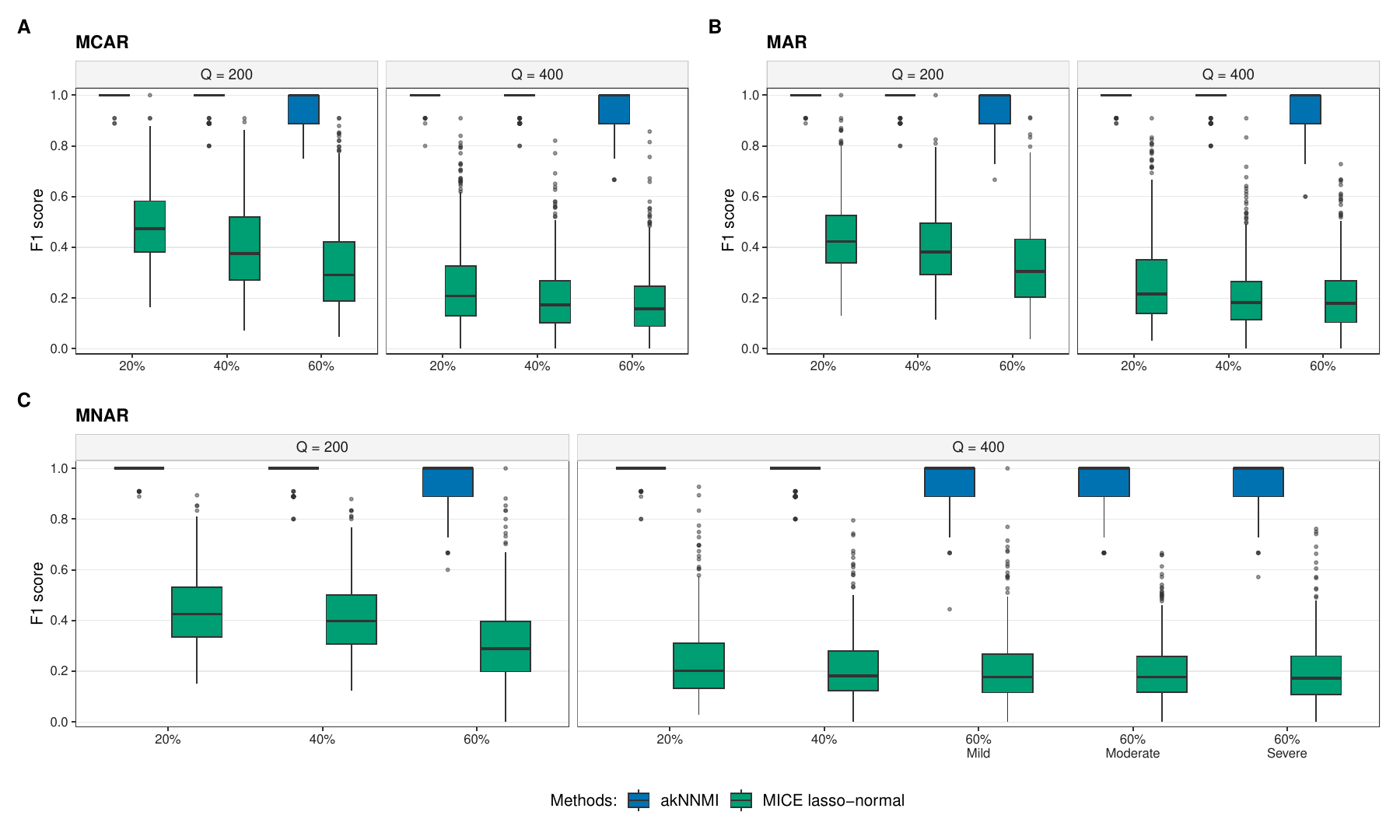}
\caption{Variable-selection performance of akNNMI and MICE
lasso-normal, using the F1 score for identifying five
informative auxiliary variables among $Q = 200, 400$ candidates.
Boxplots summarize results from $500$ simulation replicates for each setting.}
\label{fig:box_f1}
\end{figure}

Figure~\ref{fig:box_f1} compares the variable-selection performance of akNNMI and MICE lasso-normal under MCAR, MAR, and MNAR. The F1 score assessed the ability to identify the five informative auxiliary variables among $Q = 200, 400$ candidates. MICE lasso-normal was not evaluated at $Q = 600$ due to computational infeasibility. Across the primary simulation settings, akNNMI consistently achieved high F1 scores, with median values close to one across auxiliary dimensions and missing proportions. Although greater variability was observed at higher missingness proportions, particularly under MNAR with $Q=200$, akNNMI still outperformed MICE lasso-normal, whose F1 scores generally decreased as the auxiliary dimension and missing
proportion increased. This advantage persisted under the
additional moderate and severe MNAR scenarios with $Q = 400$
and $60\%$ missingness, where akNNMI maintained F1 scores
close to one with relatively limited variability, while
MICE lasso-normal continued to exhibit much lower F1 scores. These findings suggest that the Bayesian relevance-learning procedure of akNNMI effectively identified informative auxiliary variables across the simulation settings.

\begin{figure}[tbp]
\centering
\includegraphics[width=\textwidth]{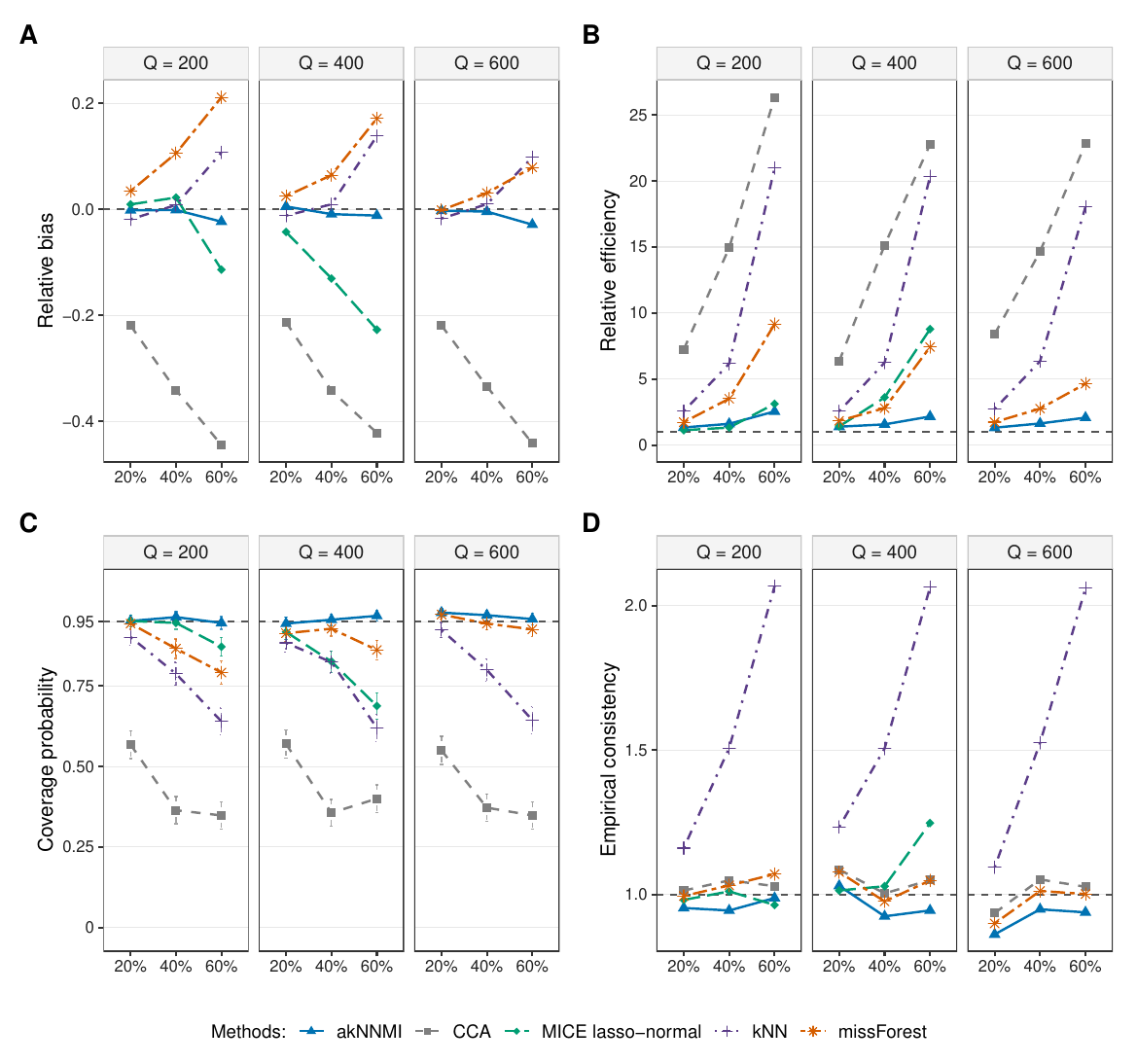}
\caption{Estimation and inferential performance of akNNMI and
competing methods under MAR across auxiliary dimensions
($Q=200$, $400$, and $600$) and missing proportions ($20\%$, $40\%$, and $60\%$). 
Panel B is relative efficiency, defined as the ratio
of the method-specific MSE to the full-data MSE; panel D is empirical consistency of standard errors, 
measured by the ratio of the empirical SD of regression coefficient estimates across replicates to the mean SE.
Results are based on $500$ simulation replicates. MICE lasso-normal was evaluated only for $Q = 200$ and $400$ due to computational constraints.}
\label{fig:mar_res}
\end{figure}

Figure~\ref{fig:mar_res} summarizes the estimation and
inferential performance of the competing methods across
auxiliary dimensions and missingness proportions under MAR.
Overall, the proposed akNNMI demonstrated good performance
across the simulation settings, with relative bias consistently
close to zero (Panel A). In contrast, CCA exhibited substantial
negative bias that became more pronounced as missingness
increased, whereas standard kNN and missForest generally
showed increasing positive bias. MICE lasso-normal also
exhibited greater bias at higher missingness proportions,
particularly for $Q = 400$. Consistent with these findings,
akNNMI maintained relatively low MSE compared with the
alternative methods (Panel B), with less increases
in estimation error as missingness increased. Its performance
also remained relatively stable as the auxiliary dimension
increased from $200$ to $600$, suggesting that the proposed
method could accommodate larger sets of candidate auxiliary
variables without much cost in estimation accuracy. In terms of statistical inference, akNNMI kept empirical coverage close to the nominal $95\%$ level across the settings (Panel C). However, CCA exhibited substantially low coverage, while standard kNN, missForest (for $Q = 200, 400$) and MICE lasso-norm showed increasing departures from the nominal level as missing proportion increased. Lastly, the ratio of empirical to estimated standard errors was slightly below one for akNNMI (Panel D), indicating generally good agreement, with a slight tendency to overestimate the empirical variability of coefficient estimates. Among the competing methods, standard kNN showed increasingly large discrepancies as missingness increased. 

Notably, MICE lasso-normal performed reasonably well across all four metrics at $Q = 200$ with $20\%$ or $40\%$ missing proportions, despite its relatively low F1 scores in Figure~\ref{fig:box_f1}. Further investigation revealed that MICE lasso-normal was able to identify all five informative auxiliary variables under these settings, but also selected numerous
noninformative variables, resulting in lower F1 scores. However, these falsely selected variables generally had small estimated effects and appeared to have limited impact on imputation
accuracy and downstream inference, as further supported by the
RMSE results in Figure~\ref{fig:rmse} in Appendix~\ref{app:add_sim_res}. Nevertheless, its performance deteriorated under more challenging settings, and its substantial computational burden precluded evaluation at $Q = 600$.

Additional results under MCAR and mild MNAR were generally
consistent with those under MAR, with akNNMI presenting better imputation accuracy and maintaining better estimation and inferential performance. Additional results, including graphical summaries of imputation RMSE and associated discussions, are provided in Appendix~\ref{app:add_sim_res}.

\begin{figure}[tbp]
\centering
\includegraphics[width=\textwidth]{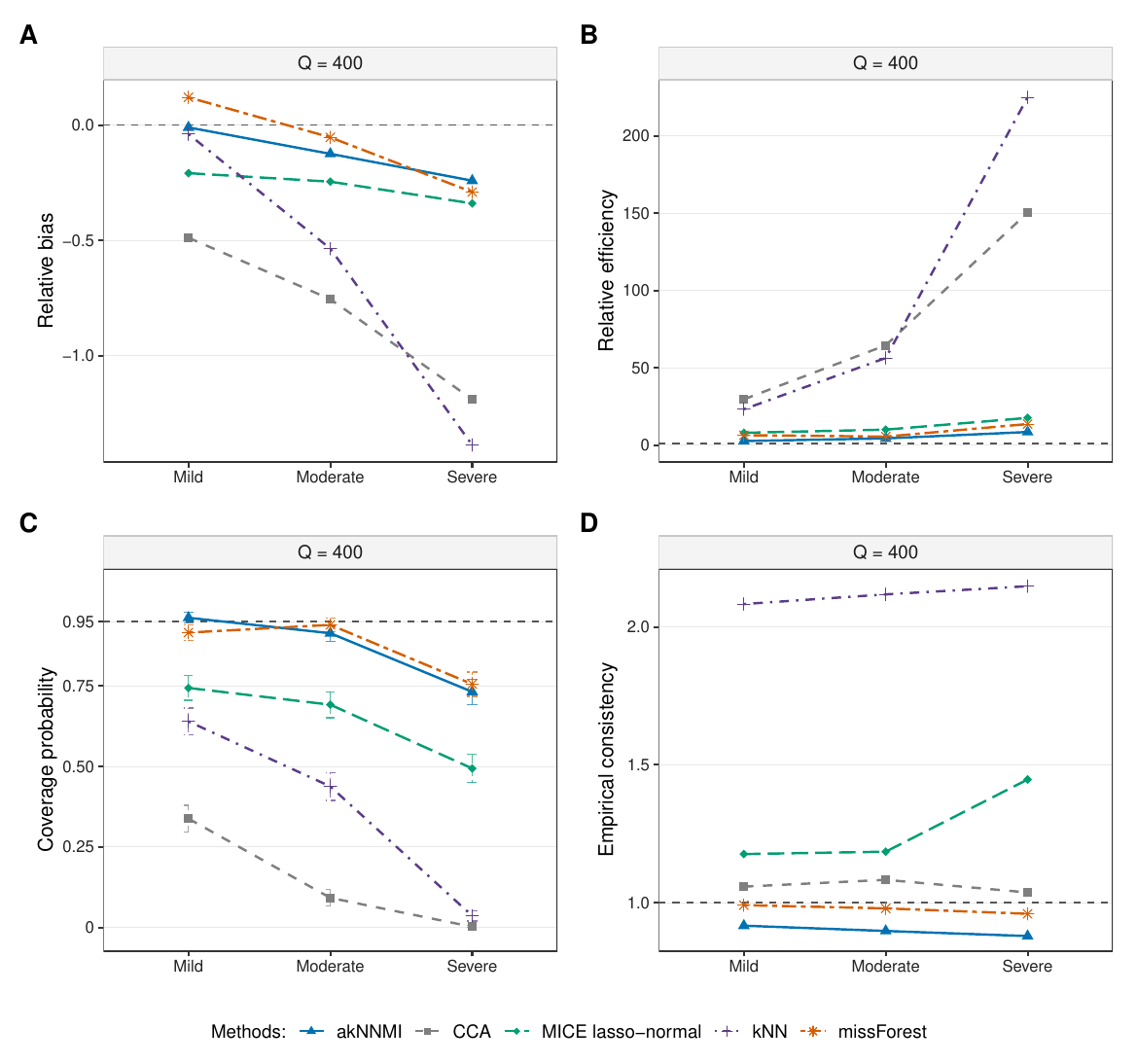}
\caption{Estimation and inferential performance of akNNMI and
competing methods under varying MNAR with $Q = 400$ auxiliary variables and $60\%$ missingness.
Panel B is relative efficiency, defined as the ratio
of the method-specific MSE to the full-data MSE; panel D is empirical consistency of standard errors, 
measured by the ratio of the empirical SD of regression coefficient estimates across replicates to the mean SE.}
\label{fig:mnar_sens}
\end{figure}

Figure~\ref{fig:mnar_sens} presents the sensitivity analysis
under progressively stronger departures from the MAR assumption, with $Q = 400$ and $60\%$ missing proportion. As the MNAR mechanism became more severe, akNNMI exhibited increasing bias (Panel A), although its bias remained much smaller than that of CCA and standard kNN. Under mild MNAR, akNNMI showed smaller absolute bias than MICE lasso-normal and missForest. However, this
advantage diminished as MNAR became more severe. The proposed method maintained lower relative MSE across the scenarios (Panel B), although its advantage over MICE lasso-normal and missForest was much less pronounced than that over CCA and standard kNN. In terms of statistical inference, the empirical coverage of
akNNMI remained close to the nominal $95\%$ level under mild
and moderate MNAR but declined obviously under
severe MNAR (Panel C), comparable to missForest but higher
than the remaining methods. Meanwhile, the ratio of empirical
to estimated standard errors remained slightly below one for
akNNMI (Panel D), whereas missForest showed the closest agreement
between empirical and estimated standard errors. 

Overall, akNNMI maintained good performance under the examined departures from MAR, although its inferential performance worsened under severe MNAR. Notably, missForest demonstrated competitive performance, particularly under moderate and severe MNAR. Its ability to accommodate nonlinear relationships and interactions
without explicitly specifying their functional forms may
partly explain these findings~\citep{stekhoven2012missforest}. 
Nevertheless, these findings may not generalize to other MNAR mechanisms and should be interpreted in the context
of the simulation settings considered in this study, given that missForest demonstrated scenario-dependent inferential performance~\citep{golchian2026missing}.

Due to Bayesian relevance learning and cross-validation for
neighborhood selection, akNNMI required more computational time
than standard kNN, with runtime comparable to missForest at
$Q = 200$. As $Q$ increased, missForest exhibited better
computational scalability, whereas MICE lasso-normal showed
the greatest increase in runtime and could not be completed
at $Q = 600$. Detailed results are provided in
Table~\ref{tab:runtime} of Appendix~\ref{app:sim_time}.

\section{Application to VMAP}
\label{sec:app}

\subsection{Study Sample and Measures}
\label{sec:app_data}

Analysis data were obtained from the Vanderbilt Memory and Aging Project~\citep[VMAP]{moore2021lower}. At enrollment, participants were required to be at least $50$ years of age with English proficiency, adequate auditory and visual acuity, and a reliable study partner. VMAP study eligibility was determined based on medical history and record review and a detailed clinical 
interview. Prospective participants were excluded from VMAP for 
having a history of conditions known to increase significantly 
confound neuropsychological or brain imaging outcomes, including 
major psychiatric illness (i.e., schizophrenia, bipolar, or a psychiatric condition severe enough to require prior hospitalization), neurological illness (e.g., stroke, 
epilepsy, multiple sclerosis, Parkinson's disease, dementia), or head injury with loss of consciousness for more than $5$ minutes. 
Participants completed a comprehensive evaluation, 
including but not limited to a fasting blood draw, clinical 
interview with medical history and medication review, and 
neuropsychological assessment.

Participants in VMAP underwent a fasting venous blood draw at baseline, with samples processed and stored as previously described~\citep{osborn2019cerebrospinalfluid}. Participants also completed a comprehensive neuropsychological assessment. The present analyses focused on standardized memory composite scores constructed from item-level cognitive assessments using bifactor latent-variable models~\citep{mukherjee2023cognitive}. Because CSF collection requires an invasive procedure (lumbar puncture), it was optional in VMAP, resulting in partially observed CSF biomarkers. CSF A$\beta$42 and A$\beta$40 concentrations were measured using Fujirebio INNOTEST enzyme-linked immunosorbent assays.

The analysis used legacy VMAP participants
($n = 336$) with normal cognition (NC) or mild cognitive impairment (MCI) at baseline. Participants whose plasma proteomic measurements failed quality control were further excluded, yielding a final analytic sample of $274$ participants, of whom $151$ ($55.1\%$) had missing CSF biomarker measurements. Table~\ref{tab:demo} summarizes their demographic characteristics. 

To illustrate the proposed high-dimensional imputation framework, we selected $337$ candidate auxiliary proteins from the Olink ``Oncology'' assay, which covers diverse biological pathways beyond cancer-specific processes. The availability of high-dimensional plasma proteomic data provides an opportunity to recover information on missing CSF biomarkers and improve statistical inference. This yielded a high-dimensional auxiliary set with dimension exceeding the sample size. 

\begin{table}[tbp]
	\centering
	\caption{Demographic characteristics of the VMAP analytic sample ($n = 274$). NHW, non-Hispanic White; \textit{APOE}4, apolipoprotein E $\varepsilon$4; FSRP, Framingham Stroke Risk Profile.}
    \setlength{\tabcolsep}{22.7pt}
	\label{tab:demo}
	\begin{tabular}{lr}
		\toprule
		Characteristic & Statistic \\
        \midrule 
		  Age (Mean $\pm$ SD, in years) & $73.0 \pm 7.3$ \\
        Sex (Female) & $42.3 \%$ \\
        Race and ethnicity (NHW) & $85.8 \%$ \\
        Education (Mean $\pm$ SD, in years) & $15.9 \pm 2.6$ \\
        {\em APOE4} carrier (Positive) & $34.3 \%$ \\
        FSRP (Mean $\pm$ SD, minus age points) & $6.4 \pm 3.1$ \\
		\bottomrule
	\end{tabular}
\end{table}

\subsection{Statistical Analysis and Results}
\label{sec:app_analysis}

We examined the association between the CSF A$\beta$42/A$\beta$40
ratio and the memory composite using linear regression. There
were no missing data for the outcome or adjusting covariates.
Thus, the CSF biomarker was the only variable requiring
imputation. The primary analysis adjusted for baseline age,
sex, race and ethnicity, education, \textit{APOE-$\varepsilon$4}
carrier status, and the Framingham Stroke Risk Profile excluding
the age component. Plasma proteins were used only as auxiliary
variables for imputation and were not included in the analysis
model.

For the proposed akNNMI, spike-and-slab priors were used to
characterize predictor relevance, and posterior feature weights
were incorporated into the adaptive distance used for donor
selection. Gibbs sampling was conducted for $5{,}000$ iterations,
with the first $2{,}000$ discarded as burn-in and every fifth
subsequent draw retained. The neighborhood size was selected
by cross-validation, and $25$ completed datasets were generated,
with estimates combined using Rubin's rules.

Consistent with the simulation study, we compared akNNMI with
MICE lasso-normal, missForest, standard kNN, and CCA. The MI procedures used $25$ completed datasets. For each method, we report the estimated CSF biomarker coefficient, its standard error, and the corresponding p-value.

\begin{table}[tbp]
    \centering
    \caption{Estimated associations between the CSF
    A$\beta$42/A$\beta$40 ratio and the memory composite
    using alternative missing-data methods.}
    \setlength{\tabcolsep}{12.3pt}
    \label{tab:vmap_res}
    \begin{tabular}{lrrr}
        \toprule
        Method & Estimate & Standard Error & P-value \\
        \midrule
        akNNMI & 2.29 & 1.13 & 0.04 \\
        MICE lasso-normal & 1.70 & 1.27 & 0.18 \\
        missForest & 3.37 & 1.41 & 0.02 \\
        Standard kNN & 4.09 & 1.42 & $<0.01$ \\
        CCA & 2.33 & 1.52 & 0.13 \\
        \bottomrule
    \end{tabular}
\end{table}

The relevance-learning stage of akNNMI identified glial
fibrillary acidic protein (GFAP) as the only plasma protein
with strong evidence of relevance for the incomplete
CSF biomarker, with a posterior inclusion probability exceeding
$0.95$. This finding is consistent with prior literature
linking plasma GFAP to amyloid-related pathology in AD
\citep{benedet2021differences, shir2022association, wojdala2023trajectories}. Subsequently, akNNMI estimated a positive, significant association between the CSF A$\beta$42/A$\beta$40 ratio and the memory composite ($\hat{\beta}=2.29$, $\text{SE} = 1.13$, $\text{p} = 0.04$). The estimated effect size was similar to that from CCA ($\hat{\beta}=2.33$, $\text{SE} = 1.52$, $\text{p} = 0.13$), but with greater precision and a statistically significant association. 

Results from the alternative imputation approaches varied in both magnitude and precision. MICE lasso-normal produced a smaller estimate ($\hat{\beta} = 1.70$, $\text{SE} = 1.27$, $\text{p} = 0.18$), while missForest and standard kNN yielded larger estimated associations, with coefficients of $3.37$ and
$4.09$, respectively, both statistically significant.
Detailed results are presented in
Table~\ref{tab:vmap_res}.

\section{Discussion}
\label{sec:dis}

In this paper, we proposed akNNMI, a multiple imputation framework that combines Bayesian relevance learning with adaptive nearest-neighbor imputation to accommodate potentially useful, high-dimensional auxiliary information. Simulation results demonstrated strong estimation and inferential performance under MAR, with relatively small bias, low MSE, and near-nominal confidence interval coverage across increasing auxiliary dimensions and missingness proportions. The Bayesian relevance-learning procedure also achieved high accuracy in identifying informative auxiliary variables, even when the candidate predictor dimension exceeded the sample size. Additional simulations under MNAR generally supported these findings, although estimation bias increased and
confidence interval coverage declined under more severe
departures from MAR. These findings highlight the value of incorporating Bayesian relevance learning into nonparametric donor-based multiple imputation, particularly when high-dimensional auxiliary information is available. The R package \texttt{aknnMI} supports method implementations and reproducible simulation studies.

In the VMAP application, akNNMI yielded a statistically
significant association between the CSF A$\beta$42/A$\beta$40 ratio and memory performance, with an effect estimate similar to that from CCA but with greater precision. In contrast, estimates from the alternative imputation methods differed more noticeably from CCA. GFAP emerged as the only plasma protein with strong posterior evidence of relevance for CSF imputation, consistent with
previous evidence linking plasma GFAP to amyloid-related
pathology in AD.

There are several limitations of the present work, motivating
future research. First, the theoretical justification of
akNNMI relies on the MAR assumption, which may not hold when
missingness depends on unobserved values. Although the simulations
demonstrated acceptable performance under certain MNAR settings,
these findings may not generalize to other MNAR mechanisms.
Second, while the implementation accommodates mixed variable
types and more general missing-data patterns, the current
numerical evaluations focused on a single incomplete continuous
covariate with fully observed candidate predictors, as in the motivating study. Further
theoretical and empirical investigations of these broader
settings are warranted. Third, Bayesian relevance learning relied on 
a linear working model, which may not fully capture nonlinear 
relationships and interactions between the incomplete variable and its
candidate predictors. Incorporating deep learning techniques
into relevance learning may provide greater flexibility in
characterizing these complex relationships. Finally, extending
akNNMI to longitudinal data while accounting for within-subject
dependence and time-varying missingness represents another
important direction for future research.

\bibliographystyle{chicago}
\bibliography{refs}

\clearpage

\appendix

\setcounter{table}{0}\renewcommand{\thetable}{S\arabic{table}}\renewcommand{\theHtable}{appendix.\arabic{table}}\renewcommand{\theHfigure}{appendix.\arabic{figure}}

\setcounter{figure}{0}
\renewcommand{\thefigure}{S\arabic{figure}}

\section{Prior Specification and Sampling Strategy for akNNMI}
\label{app:aknnmi_prior}

Bayesian relevance learning follows the Gaussian working model in Equation~\eqref{eq:lmeXp}. The \texttt{aknnMI} R package allows users to customize prior specifications for individual candidate predictors, as detailed in the package vignette. By default, the outcome is always included in the
relevance-learning model, with its coefficient assigned a $\mathcal{N}(0, 4)$ prior. The remaining predictors are assigned independent spike-and-slab priors, with a prior inclusion probability of $0.02$ and a $\mathcal{N}(0,4)$ slab distribution. A flat prior is assigned to the intercept, while the residual
variance follows an inverse Gamma prior given by $\mathrm{IG}(2,1)$. Posterior sampling follows a standard Gibbs procedure for Gaussian spike-and-slab regression~\citep{george1993variable}, iteratively updating the model parameters and inclusion indicators from their full conditional distributions. The retained posterior draws are then used to construct adaptive relevance weights for imputation.

\section{Proof of Theorem~\ref{thm:adaptive_localization}}
\label{app:proof_adaptive_localization}

\begin{proof}
Fix a posterior draw $m$ and condition on $\bm{V}_i^{(p)} = \bm{v}_0$ and $R_{pi} = 0$. For clarity, we restore the
dependence of the posterior feature weights and adaptive distance on $n$, writing $\tilde{\bm{w}}_{p, n}^{(m)}$ and $\Delta_n^{(m)}$, respectively. For each $q$, define $C_q = \sup_{a,b}\operatorname{dist}_q(a,b) < \infty$.
Because the limiting weights (i.e., $w_{pq}^\ast$) are nonnegative and sum to one,
$\mathcal{A}_p$ is nonempty. Moreover, a positively weighted sum of
the componentwise metrics is a bounded metric on the active predictor space. Thus, we know
\[
d_p^\ast(\bm{v}, \bm{v}') = \sum_{q \in \mathcal{A}_p}
w_{pq}^\ast\operatorname{dist}_q(v_q, v_q')
\]
is bounded. Note $w_{pq}^\ast = 0$ for $q \notin \mathcal{A}_p$. The limiting distance can be equivalently written as a sum over all
$q = 1, \ldots, Q_p$. Therefore, by the triangle inequality and the definition of $C_q$, we get
\[\sup_{\bm{v},\bm{v}'}\left|\Delta_n^{(m)}(\bm{v}, \bm{v}')
- d_p^\ast(\bm{v}, \bm{v}')\right| \le \sum_{q = 1}^{Q_p}
C_q\left|\tilde{w}_{pq,n}^{(m)} - w_{pq}^\ast\right| \xrightarrow{P} 0,\]
since $Q_p$ is fixed, together with the assumption of $\tilde{\bm{w}}_{p,n}^{(m)} \xrightarrow{P} \bm{w}_p^\ast$.

 To establish neighborhood localization, for $r > 0$, we define
\[
M_n(r) = \sum_{i' = 1}^n R_{pi'} \mathbf{1}\left\{d_p^\ast \left(
\bm{V}_{i', \mathcal{A}_p}^{(p)}, \bm{v}_{0, \mathcal{A}_p}\right)
< r\right\},
\]
which represents the number of observed donors within distance $r$ of the target under $d_p^\ast$. For convenience, we denote the local donor-availability assumption as
\[
\pi_r := \Pr\left\{R_p = 1, d_p^\ast\left(\bm{V}_{\mathcal{A}_p}^{(p)}, \bm{v}_{0,\mathcal{A}_p}\right) < r\right\} > 0.
\]
The weak law of large numbers gives
\[
\frac{M_n(r)}{n} \xrightarrow{P} \pi_r.
\]
Furthermore, we know
\[
\frac{k_n}{n} = \frac{k_n}{n_p} \times \frac{n_p}{n} \xrightarrow{P} 0,
\]
by the assumption of $k_n / n_p \xrightarrow{P} 0$ and the fact $0\le n_p / n\le 1$. The fundamental algebraic property of in-probability convergence gives
\[
\frac{M_n(r) - k_n}{n} \xrightarrow{P} \pi_r,
\]
which further implies
\[\Pr\{M_n(r) \ge k_n\} = \Pr\left\{\frac{M_n(r) - k_n}{n} \ge 0 \right\} \ge \Pr\left\{\left|\frac{M_n(r) - k_n}{n} - \pi_r
\right| < \frac{\pi_r}{2}\right\} \rightarrow 1.\]

Suppose that $\rho_{n, k_n}^\ast$ denotes the $k_n$th smallest value in $\{d_p^\ast(\bm{V}_{i', \mathcal{A}_p}^{(p)}, \bm{v}_{0, \mathcal{A}_p}): i' \in \mathcal{D}_p\}$. The above result suggests
\[
\Pr\left(\rho_{n, k_n}^\ast \ge r \right) = \Pr\{M_n(r) < k_n\}
\rightarrow 0
\]
for every $r > 0$. Therefore, we have $\rho_{n, k_n}^\ast \xrightarrow{P} 0$.

For simplicity, we denote $\delta_n^{(m)} := \sup_{\bm{v},\bm{v}'}|\Delta_n^{(m)}(\bm{v},\bm{v}') - d_p^\ast(\bm{v}_{\mathcal{A}_p}, \bm{v}'_{\mathcal{A}_p})|$, and we have shown $\delta_n^{(m)} \xrightarrow{P} 0$. By the definition of $\rho_{n,k_n}^\ast$, we know that at least $k_n$ observed donors satisfy $d_p^\ast(\bm{V}_{i', \mathcal{A}_p}^{(p)},
\bm{v}_{0, \mathcal{A}_p}) \le \rho_{n, k_n}^\ast$. Therefore, we have
\[
\Delta_n^{(m)}\left(\bm{V}_{i'}^{(p)},\bm{v}_0
\right) \le d_p^\ast\left(\bm{V}_{i',\mathcal{A}_p}^{(p)},
\bm{v}_{0,\mathcal{A}_p}\right) + \delta_n^{(m)} \le \rho_{n,k_n}^\ast + \delta_n^{(m)}.
\]
Because $\mathcal{N}_{m,k_n}(i)$ contains the $k_n$ nearest observed donors under $\Delta_n^{(m)}$, we get
\[
\max_{i' \in \mathcal{N}_{m, k_n}(i)} \Delta_n^{(m)}
\left(\bm{V}_{i'}^{(p)}, \bm{v}_0\right) \le \rho_{n, k_n}^\ast + \delta_n^{(m)}.
\]
On the other hand, by the definition of $\delta_n^{(m)}$, we know, 
\[d_p^\ast\left(\bm{V}_{i', \mathcal{A}_p}^{(p)}, \bm{v}_{0,\mathcal{A}_p}\right) \le \Delta_n^{(m)}\left(
\bm{V}_{i'}^{(p)}, \bm{v}_0\right) + \delta_n^{(m)}
\]
for every donor $i' \in \mathcal{N}_{m, k_n}(i)$. Finally, we arrive at
\[
\max_{i' \in \mathcal{N}_{m,k_n}(i)}d_p^\ast\left(\bm{V}_{i', \mathcal{A}_p}^{(p)}, \bm{v}_{0,\mathcal{A}_p}\right) \le \rho_{n, k_n}^\ast + 2 \delta_n^{(m)},
\]
and the in-probability convergences for $\rho_{n, k_n}^\ast$ and $\delta_n^{(m)}$ ensure the neighborhood localization conclusion stated in the theorem.
\end{proof}

\section{Proof of Theorem~\ref{thm:adaptive_knn}}
\label{app:proof_adaptive_knn}

We first list the additional conditions (A1)--(A4).
\begin{enumerate}
\item[(A1)] Assume that the missingness mechanism satisfies MAR, i.e., $R_p \perp\!\!\!\perp X_p \mid \bm{V}^{(p)}$.
\item[(A2)] Assume that $\mu_p(\bm{v})$ depends only on $\bm{v}_{\mathcal{A}_p}$ and satisfies local continuity of the conditional mean:
\[
\sup_{\bm{v}: d_p^\ast(\bm{v}_{\mathcal{A}_p},
\bm{v}_{0,\mathcal{A}_p}) \le  r} \left|
\mu_p(\bm{v}) - \mu_p(\bm{v}_0) \right|
\rightarrow 0, 
\]
as $r \downarrow 0$.
\item[(A3)] For each fixed $m$, let $\mathcal{F}_n^{(m)} =
\sigma(\{\bm{V}_{i'}^{(p)}, R_{pi'}\}_{i' = 1}^n, \tilde{\bm{w}}_{p, n}^{(m)}, k_n)$ denote the information used to construct the adaptive neighborhood and donor weights. Assume that the dependence induced by relevance learning and neighborhood selection is asymptotically negligible, in
the following sense:
\begin{align*}
    a_n^{(m)} &= \max_{i' \in \mathcal{N}_{m, k_n}(i)} \left|\mathbb{E}\left(e_{pi'} \mid \mathcal{F}_n^{(m)} \right)\right| \xrightarrow {P} 0, \\
    b_n^{(m)} &= \max_{i' \in \mathcal{N}_{m,k_n}(i)} \mathbb{E} \left(e_{pi'}^2 \mid \mathcal{F}_n^{(m)} \right) = O_P(1), \\
    c_n^{(m)} &= \max_{i' \neq j' \in \mathcal{N}_{m,k_n}(i)} \left|\operatorname{Cov} \left(e_{pi'}, e_{pj'} \mid \mathcal{F}_n^{(m)}\right)\right| \xrightarrow{P} 0.
\end{align*}
\item[(A4)] Assume that the normalized inverse-distance weights satisfy the no-dominant donor condition: $\max_{i' \in \mathcal{N}_{m, k_n}(i)} \kappa^{(m)}(i, i') \xrightarrow{P} 0$.
\end{enumerate}

\begin{proof}
We fix $m$ throughout the proof. By construction, we know $\kappa^{(m)}(i, i') \ge 0$ for all $i' \in \mathcal{N}_{m,k_n}(i)$ and $\sum_{i' \in \mathcal{N}_{m,k_n}(i)} \kappa^{(m)}(i,i') = 1$. Under Assumption (A1), we have
\[
\mathbb{E} \left(X_p \mid \bm{V}^{(p)} = \bm{v}, R_p = 1
\right) = \mathbb{E}\left(X_p \mid \bm{V}^{(p)}=\bm{v}
\right) = \mu_p(\bm{v}).
\]
Thus, observed donors have the same conditional mean as the target
population at a given predictor profile.

Furthermore, by the definition of $e_{pi'}$, we decompose
\begin{align*}
\widehat{\mu}_{p,n}^{(m)}(\bm{v}_0) - \mu_p(\bm{v}_0)
&= \sum_{i' \in \mathcal{N}_{m, k_n}(i)}\kappa^{(m)}(i, i')
\left\{\mu_p\left(\bm{V}_{i'}^{(p)}\right) -
\mu_p(\bm{v}_0)\right\} + \sum_{i'\in\mathcal{N}_{m,k_n}(i)}
\kappa^{(m)}(i,i')e_{pi'} \\
&=: B_n^{(m)} + C_n^{(m)},
\end{align*}
and will evaluate the asymptotics of $B_n^{(m)}$ and $C_n^{(m)}$ one by one.

We first consider $B_n^{(m)}$. By Theorem~\ref{thm:adaptive_localization} and Assumption (A2), we know
\[
\max_{i' \in \mathcal{N}_{m,k_n}(i)}\left|\mu_p\left(\bm{V}_{i'}^{(p)}\right) - \mu_p(\bm{v}_0)
\right| \xrightarrow{P} 0.
\]
Since the donor weights are nonnegative and sum to one, we have
\[
|B_n^{(m)}| \le \sum_{i' \in \mathcal{N}_{m, k_n}(i)}
\kappa^{(m)}(i, i')\left|\mu_p\left(\bm{V}_{i'}^{(p)}\right) - \mu_p(\bm{v}_0) \right| \le \max_{i' \in \mathcal{N}_{m, k_n}(i)}
\left|\mu_p\left(\bm{V}_{i'}^{(p)}\right) - \mu_p(\bm{v}_0)\right| \xrightarrow{P} 0.
\]

We next consider $C_n^{(m)}$. By the fundamental property of conditional expectation and the triangle inequality, we know,
\[
\left|\mathbb{E}\left(C_n^{(m)} \mid \mathcal{F}_n^{(m)}\right)\right| = \left|\sum_{i' \in \mathcal{N}_{m, k_n}(i)} \kappa^{(m)}(i,i')
\mathbb{E}\left(e_{pi'} \mid \mathcal{F}_n^{(m)}\right) \right|
\le a_n^{(m)} \sum_{i'\in \mathcal{N}_{m,k_n}(i)} \kappa^{(m)}(i,i')
= a_n^{(m)},
\]
which converges to $0$ in probability according to Assumption (A3). Moreover, we have
\begin{align*}
    \operatorname{Var}\left(C_n^{(m)} \mid \mathcal{F}_n^{(m)}\right) &= \sum_{i' \in \mathcal{N}_{m, k_n}(i)} \left\{\kappa^{(m)} (i, i') \right\}^2 \operatorname{Var}\left(e_{pi'} \mid \mathcal{F}_n^{(m)}\right) \\ 
    &\qquad{} + \sum_{\substack{i',j'\in\mathcal N_{m,k_n}(i)\\ i'\ne j'}}\kappa^{(m)}(i, i')\kappa^{(m)}(i, j')\operatorname{Cov} \left(e_{pi'}, e_{pj'} \mid \mathcal{F}_n^{(m)}\right) \\
    &\le b_n^{(m)} \sum_{i' \in \mathcal{N}_{m, k_n}(i)}\left\{\kappa^{(m)}(i,i')\right\}^2 + c_n^{(m)} \sum_{\substack{i',j'\in\mathcal N_{m,k_n}(i)\\ i'\ne j'}}\kappa^{(m)}(i, i') \kappa^{(m)}(i, j') \\
    &\le b_n^{(m)} \max_{i' \in \mathcal{N}_{m,k _n}(i)}\kappa^{(m)}(i, i') + c_n^{(m)},
\end{align*}
which converges to $0$ in probability according to Assumptions (A3) and (A4).

Combining the conditional mean and variance bounds gives
\begin{equation}
    \label{eq:Esq}
    \mathbb{E}\left\{\left(C_n^{(m)}\right)^2 \mid \mathcal{F}_n^{(m)}\right\} \xrightarrow{P} 0.
\end{equation}
For any $\eta > 0$, conditional Markov's inequality gives
\[
\Pr\left(|C_n^{(m)}| > \eta \mid \mathcal{F}_n^{(m)}\right) \le
\min\left\{1, \frac{\mathbb{E}\left\{(C_n^{(m)})^2 \mid \mathcal{F}_n^{(m)}\right\}}{\eta^2}\right\}.
\]
For simplicity, define $Z_n := \Pr(|C_n^{(m)}| > \eta \mid \mathcal{F}_n^{(m)})$. Hence, $Z_n$ is bounded, and accordingly uniformly integrable. In addition, Equation~\eqref{eq:Esq} suggests $Z_n \xrightarrow{P} 0$. Finally, the unconditional probability satisfies
\[
\Pr\left(|C_n^{(m)}| > \eta\right) = \mathbb{E}\left(\mathbf{1}\left\{|C_n^{(m)}| > \eta\right\}\right) = \mathbb{E}\left[\mathbb{E}\left(\mathbf{1}\left\{|C_n^{(m)}| > \eta\right\} \mid \mathcal{F}_n^{(m)}\right)\right] = \mathbb{E}(Z_n),
\]
which converges to $0$. Therefore, we have $C_n^{(m)} \xrightarrow{P} 0$. This completes the proof.
\end{proof}

\section{Simulation Details}
\label{app:sim_details}

\subsection{Data Generation}
\label{app:gen_dat}

We considered $n = 350$ subjects and $500$ simulation replicates per setting, varying the auxiliary dimension $Q \in \{200, 400, 600\}$, missing proportion
in $\{0.2, 0.4, 0.6\}$, and missingness mechanism (MCAR, MAR, or MNAR). For each subject, the auxiliary variables were generated from
$\bm{Z}_i \sim \mathcal{N}_Q(\mathbf{0},\bm{\Sigma})$, with a block correlation structure comprising $40$ variables per block. The covariance matrix was specified as
\[
\Sigma_{jk} =
\begin{cases}
1, & j = k, \\
0.35, & j \ne k \text{ within the same block}, \\
0.05, & j, k \text{ in different blocks}.
\end{cases}
\]
This resulted in $5$, $10$, and $15$ blocks for $Q = 200$, $400$, and $600$, respectively. The auxiliary variables were standardized within each simulated dataset before generating $X$, with the notation $\bm{Z}_i$ retained for the standardized variables. Five auxiliaries, selected from separate
blocks, were designated as informative and contributed linear, nonlinear, and interaction effects to $X$. The remaining auxiliaries had no direct effects on $X$. Independently, we generated $C_{1i} \sim \mathcal{N}(0, 1)$ and
$C_{2i} \sim \mathrm{Bernoulli}(0.5)$.

Specifically, the five informative auxiliaries were the first variables from the first five blocks, and the predictor, $X$, was generated as
\begin{align*}
X_i &= 0.35C_{1i} - 0.25C_{2i} + 0.64Z_{1,i} + 0.58Z_{41,i} + 0.52Z_{81,i} + 0.46Z_{121,i} + 0.4Z_{161,i} \\
&\qquad{}+ 0.072(Z_{1,i}^2 - 1) + 0.064\sin(Z_{41,i}) + 0.056Z_{81,i}Z_{121,i} + 0.04\cos(Z_{161,i}) + \varepsilon_{Xi},
\end{align*}
where $\varepsilon_{Xi} \sim \mathcal{N}(0, 0.76^2)$ was drawn independently
of the other variables. The predictor $X$ was subsequently standardized before entering the outcome model in Section~\ref{sec:data_gen}.

\subsection{Missing Data Generation}
\label{app:gen_missing}

Only $X$ was subject to missingness, with the observation indicator $R$ defined in Section~\ref{sec:overview}. For MAR and MNAR, the log odds of missingness were specified as
\begin{align*}
\mathrm{logit}\Pr(R_i=0 \mid X_i, Y_i, C_{1i}, C_{2i},\bm{Z}_i)
&= \alpha + 1.15Y_i + 0.25C_{1i} + 0.25C_{2i} + 0.75Z_{1,i} + 0.65Z_{41,i} \\
&\qquad{}+ 0.5Z_{81,i} + 0.4Z_{121,i} + 0.3Z_{161,i} +\eta_X X_i + \eta_{XY}X_iY_i.
\end{align*}
Before missing data generation, $Y$, $C_1$, and all five auxliary variables were standardized under both MAR and MNAR. Under MNAR, $X$ and the interaction term of $X$ and $Y$ were also standardized. The parameters $\eta_X$ and $\eta_{XY}$ governing the missingness mechanisms are summarized in Table~\ref{tab:eta}.

\begin{table}[tbp]
\centering
\setlength{\tabcolsep}{16pt}
\caption{Parameter specifications for the MAR and MNAR mechanisms.}
\label{tab:eta}
\begin{tabular}{lcc}
\toprule
Mechanism & $\eta_X$ & $\eta_{XY}$ \\
\midrule
MAR & $0$ & $0$ \\
Mild MNAR & $0.85$ & $0$ \\
Moderate MNAR & $1.75$ & $2$ \\
Severe MNAR & $1.75$ & $3.5$ \\
\bottomrule
\end{tabular}
\end{table}

For each replicate, the intercept, $\alpha$, was calibrated so that the average missingness probability across subjects matched the target proportion ($20\%$, $40\%$, or $60\%$), while keeping the remaining coefficients fixed. Missingness in $X$ was then generated independently for each subject according to the corresponding probability.

\section{Example Diagnostics}
\label{app:diag}

\begin{figure}[tbp]
\centering
\includegraphics[page = 1, width=\textwidth]{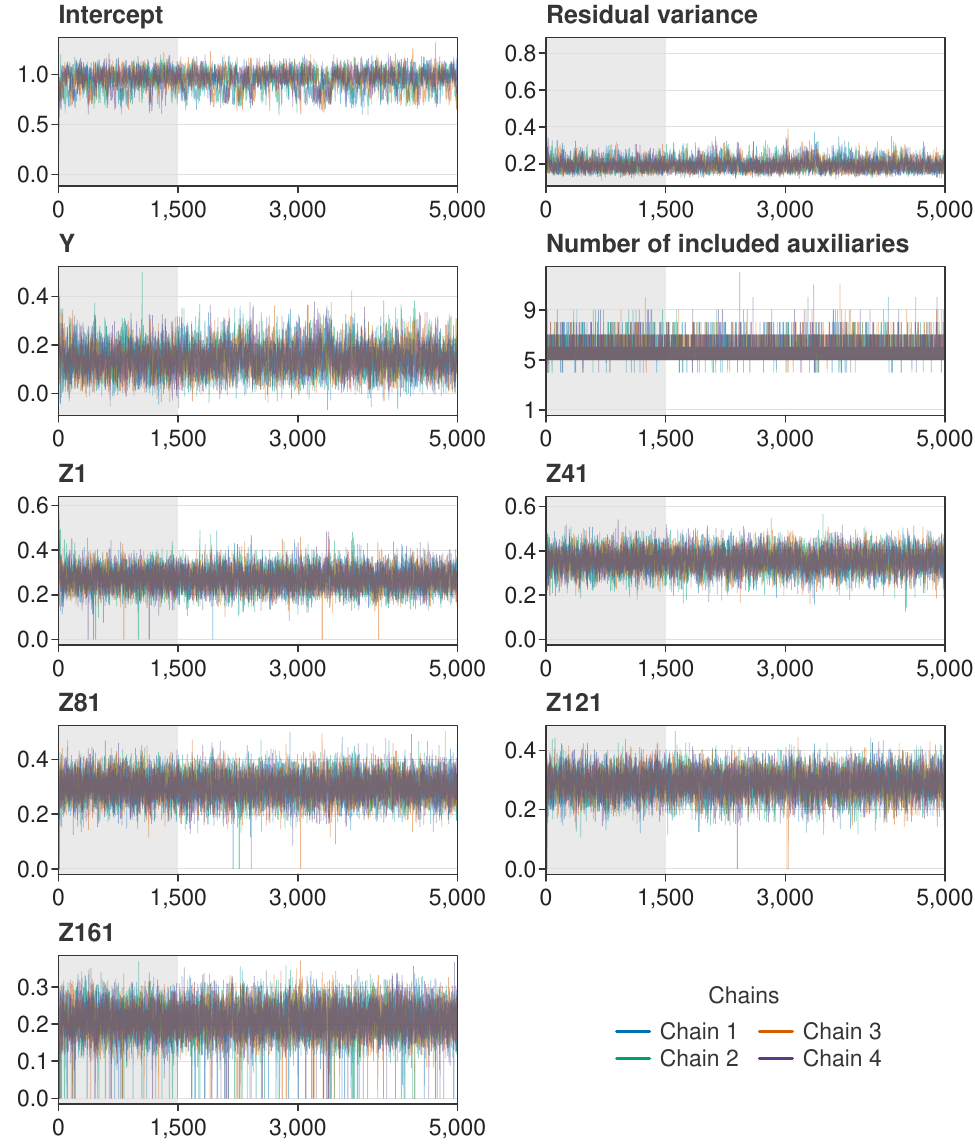}
\caption{Trace plots from four chains under MAR ($n=350$, $Q=600$, and $60\%$ missingness). Panels display the intercept, residual variance, coefficients for $Y$, and the five informative auxiliaries, and the number of included auxiliaries. Each chain ran for $5{,}000$ iterations, with the first
$1{,}500$ discarded as burn-in.}
\label{fig:gibbs_traces}
\end{figure}

Figure~\ref{fig:gibbs_traces} shows traces across the four chains, with no apparent trends in the intercept, residual variance, or outcome coefficient
after burn-in. The number of included auxiliaries fluctuated mostly around five to seven, while individual coefficients occasionally switched between zero and nonzero values. Overall, the trace plots suggest reasonable mixing.

\section{Additional Simulation Results}
\label{app:add_sim_res}

\begin{figure}[tbp]
\centering
\includegraphics[width=\textwidth]{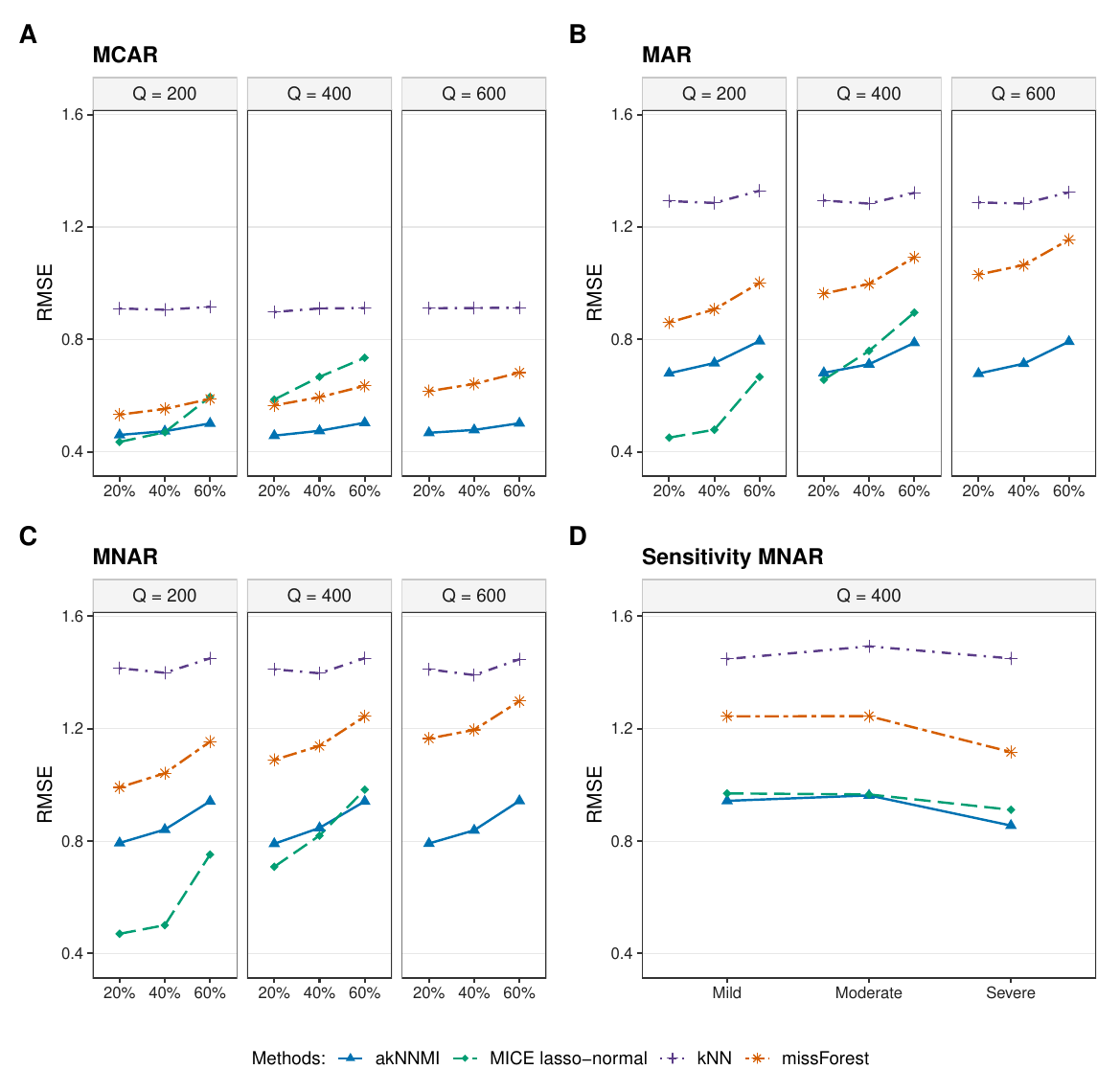}
\caption{Imputation accuracy of akNNMI and competing methods, measured by RMSE. Panels A--C vary auxiliary dimensions ($Q=200$, $400$, and $600$) and missingness proportions ($20\%$, $40\%$, and $60\%$), while Panel D considers $Q = 400$ with $60\%$ missingness. Results are based on $500$ simulation replicates. MICE lasso-normal was evaluated only for $Q=200$ and $400$ due to computational constraints.}
\label{fig:rmse}
\end{figure}

Figure~\ref{fig:rmse} summarizes imputation accuracy across
the simulation settings. MICE lasso-normal and akNNMI generally
outperformed the other methods. MICE lasso-normal achieved
lower RMSE under less challenging MAR and MNAR settings, but
this advantage diminished as the auxiliary dimension and
missingness proportion increased. On the other hand, akNNMI
maintained relatively stable imputation accuracy and achieved
slightly lower RMSE under severe MNAR.

\begin{figure}[tbp]
\centering
\includegraphics[width=\textwidth]{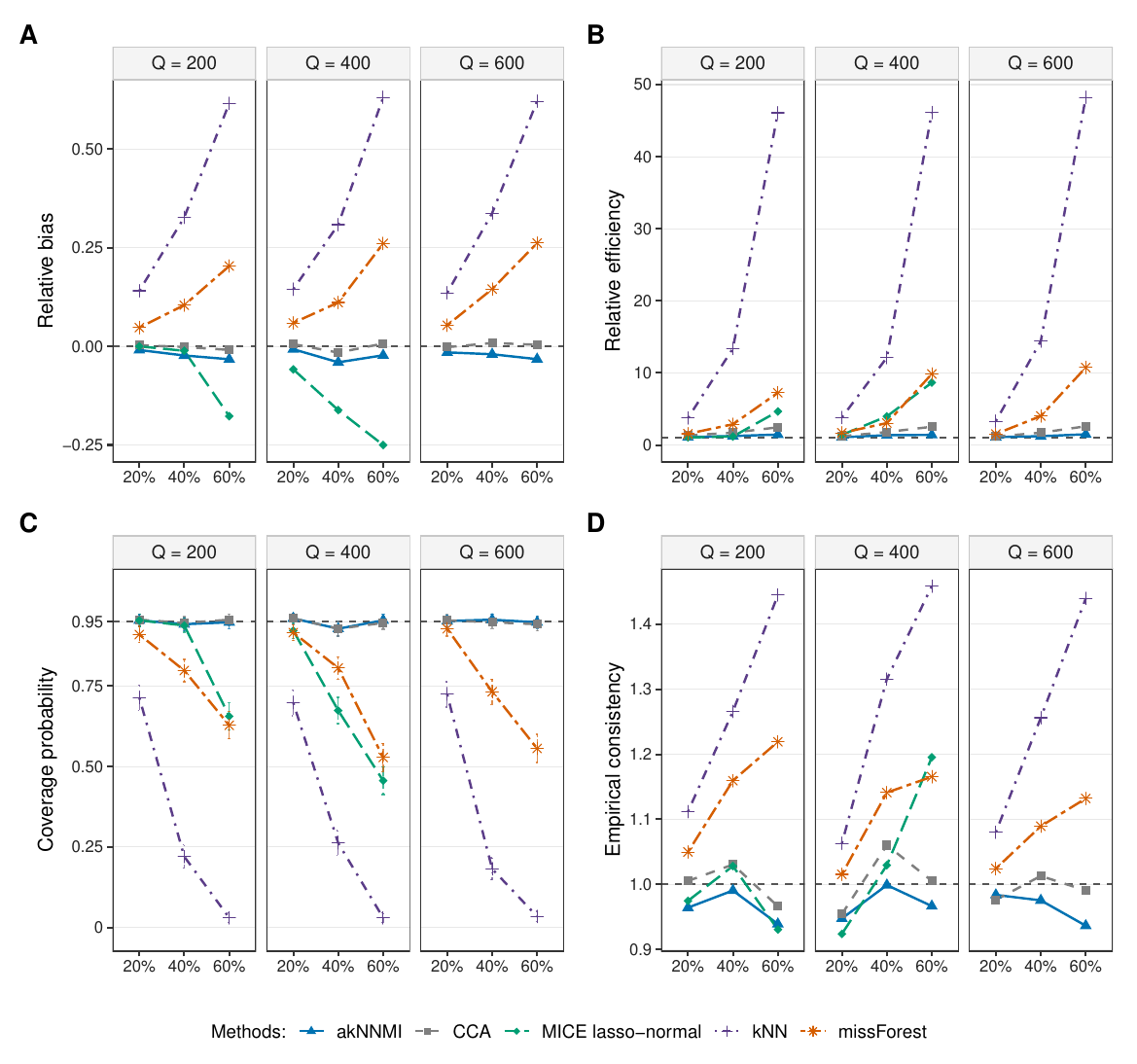}
\caption{Estimation and inferential performance of akNNMI and
competing methods under MCAR across auxiliary dimensions
($Q=200$, $400$, and $600$) and missing proportions ($20\%$, $40\%$, and $60\%$). Panel B is relative efficiency, defined as the ratio
of the method-specific MSE to the full-data MSE; panel D is empirical consistency of standard errors, 
measured by the ratio of the empirical SD of regression coefficient estimates across replicates to the mean SE. Results are based on $500$ simulation replicates. MICE lasso-normal was evaluated only for $Q = 200$ and $400$ due to computational constraints.}
\label{fig:mcar_res}
\end{figure}

Under MCAR as shown in Figure~\ref{fig:mcar_res}, CCA maintained
negligible bias and near-nominal coverage across auxiliary
dimensions and missingness proportions, as expected. However,
its relative MSE increased with missingness due to the
reduced number of complete observations. In comparison,
akNNMI did not exhibit bias, but achieved lower relative
MSE while maintaining coverage close to the nominal $95\%$
level. Among the competing imputation methods, standard kNN presented large bias that increased obviously with missingness, together with a
notable increase in relative MSE and severe under-coverage. Similarly, missForest also showed increasing positive bias and declining coverage as missingness increased. MICE lasso-normal performed reasonably well at smaller missing proportions, but its bias and inferential performance became worse as missingness and auxiliary dimension
increased. 

\begin{figure}[tbp]
\centering
\includegraphics[width=\textwidth]{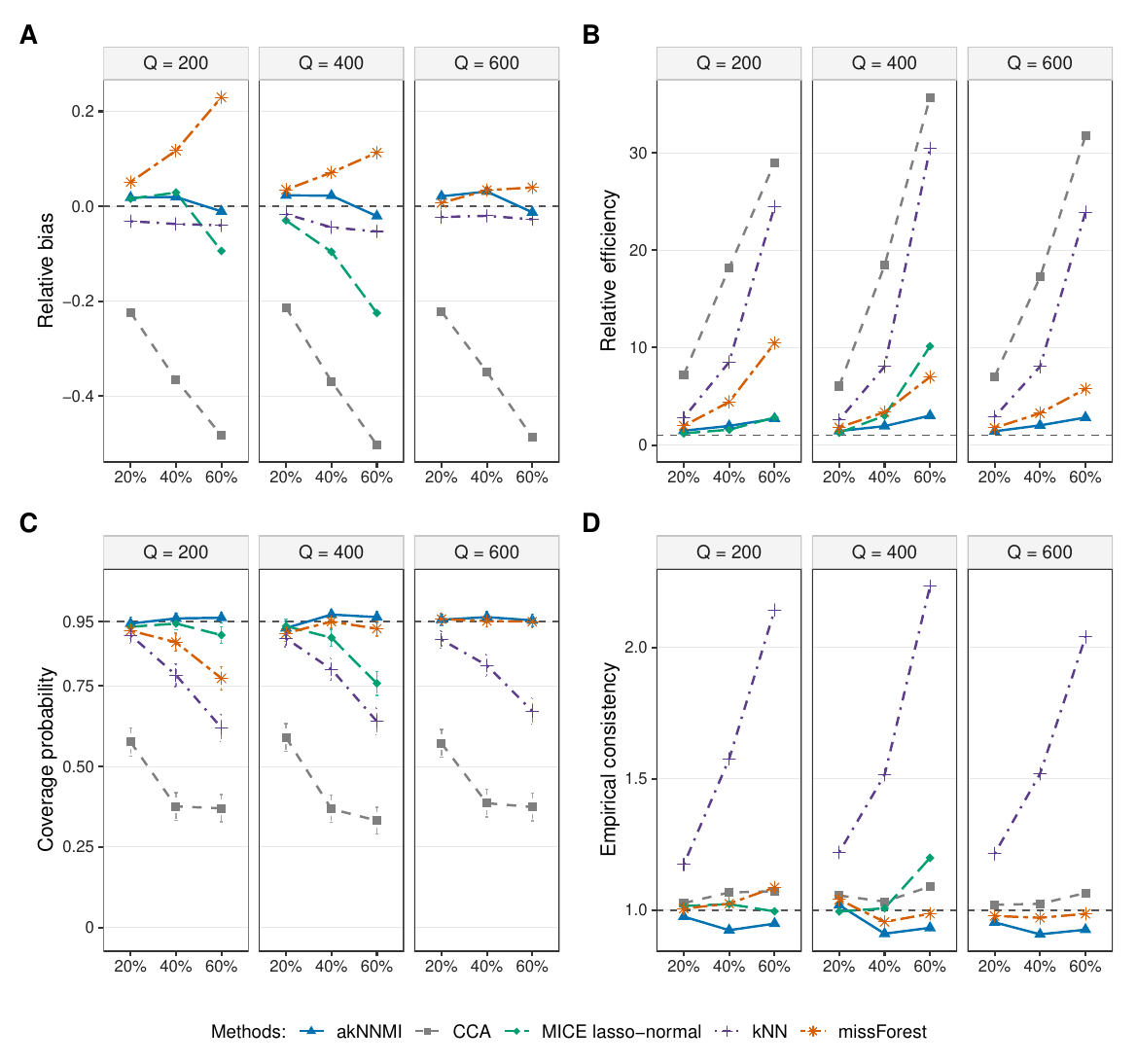}
\caption{Estimation and inferential performance of akNNMI and
competing methods under mild MNAR across auxiliary dimensions
($Q=200$, $400$, and $600$) and missing proportions ($20\%$, $40\%$, and $60\%$). Panel B is relative efficiency, defined as the ratio
of the method-specific MSE to the full-data MSE; panel D is empirical consistency of standard errors, 
measured by the ratio of the empirical SD of regression coefficient estimates across replicates to the mean SE. Results are based on $500$ simulation replicates. MICE lasso-normal was evaluated only for $Q = 200$ and $400$ due to computational constraints.}
\label{fig:mnar_res}
\end{figure}

Under the mild MNAR setting as shown in Figure~\ref{fig:mnar_res}, akNNMI presented small coefficient bias and satisfactory nominal coverage across auxiliary dimensions and missing proportions. Although
its relative MSE increased with missingness, it remained lower
than that of CCA, standard kNN, and missForest. The reported
standard errors were slightly larger than the empirical SDs, suggesting conservative variance estimation. MICE lasso-normal was competitive under less challenging settings, but exhibited increasing bias and MSE at higher missingness proportions, particularly for $Q = 400$, presenting a substantial decline in coverage. In contrast, missForest showed relatively stable performance at $Q = 600$, with coverage comparable to akNNMI despite higher MSE. 

\section{Computational Time}
\label{app:sim_time}

Computational time was evaluated across the primary simulation
settings, including the complete imputation procedure but
excluding data generation and subsequent regression analyses.
As shown in Table~\ref{tab:runtime}, akNNMI had runtimes
comparable to missForest at lower auxiliary dimensions but
exhibited greater variability and computational cost as $Q$
increased. MICE lasso-normal was relatively fast at $Q = 200$,
but its runtime increased substantially at $Q = 400$, and
the simulations at $Q = 600$ could not be completed within
the allotted computational time.

\begin{table}[p]
\centering
\small
\setlength{\tabcolsep}{7.8pt}
\renewcommand{\arraystretch}{1.18}
\caption{Elapsed time (in seconds), reported as the range across
$500$ simulation replicates; MICE lasso-normal results were
unavailable for $Q = 600$ due to computation burden.}
\label{tab:runtime}
\begin{tabular*}{\textwidth}{@{\extracolsep{\fill}}llrrrrr}
\toprule Mechanism & $Q$ & missingness & akNNMI & MICE lasso-normal & kNN & missForest \\ 
\midrule
\multirow{9}{*}{MCAR} & \multirow{3}{*}{200} & 20\% & 14.8--31.8 & 5.1--5.5 & 0.018--0.027 & 27.6--30 \\
 &  & 40\% & 10.8--26.5 & 3.6--5.2 & 0.019--0.062 & 20.2--21.1 \\
 &  & 60\% & 8.4--24.3 & 12.5--15.2 & 0.021--0.028 & 11.5--14.7 \\
 \cmidrule{3-7}
 & \multirow{3}{*}{400} & 20\% & 26.5--56.2 & 138.6--159.7 & 0.017--0.03 & 29.3--33.6 \\
 &  & 40\% & 19.7--48 & 216--235.1 & 0.02--0.025 & 22.4--25.2 \\
 &  & 60\% & 15--43.7 & 286.9--301.4 & 0.019--0.03 & 14.4--16.1 \\
 \cmidrule{3-7}
 & \multirow{3}{*}{600} & 20\% & 38.1--79.5 & --- & 0.018--0.023 & 33.5--38.8 \\
 &  & 40\% & 27.5--71.1 & --- & 0.02--0.025 & 24.5--27.5 \\
 &  & 60\% & 21.2--63.6 & --- & 0.021--0.027 & 15.5--20.5 \\
\midrule
\multirow{9}{*}{MAR} & \multirow{3}{*}{200} & 20\% & 14.8--30.7 & 5--5.9 & 0.018--0.026 & 28.8--31.8 \\
 &  & 40\% & 11.4--26.1 & 4--5.4 & 0.019--0.024 & 20.4--23.6 \\
 &  & 60\% & 8.5--24.8 & 13.7--15.9 & 0.021--0.028 & 12--13.5 \\
 \cmidrule{3-7}
 & \multirow{3}{*}{400} & 20\% & 26.6--56.6 & 138.6--152.6 & 0.019--0.03 & 32.2--33.2 \\
 &  & 40\% & 20.4--49.5 & 218.5--229.3 & 0.019--0.026 & 22.5--26.4 \\
 &  & 60\% & 15--46.2 & 285.9--320.6 & 0.021--0.028 & 14.9--17.3 \\
 \cmidrule{3-7}
 & \multirow{3}{*}{600} & 20\% & 38.7--83.4 & --- & 0.021--0.028 & 32.5--36.2 \\
 &  & 40\% & 28.2--71.7 & --- & 0.019--0.023 & 26--29.4 \\
 &  & 60\% & 22.7--65.9 & --- & 0.021--0.039 & 18.1--22.7 \\
\midrule
\multirow{9}{*}{MNAR} & \multirow{3}{*}{200} & 20\% & 14.8--29.6 & 5.1--5.9 & 0.018--0.03 & 26.9--30.2 \\
 &  & 40\% & 11.4--26.8 & 4.2--5.6 & 0.02--0.027 & 19.7--22.5 \\
 &  & 60\% & 8.9--24.6 & 11.8--14.9 & 0.02--0.028 & 12.6--14.1 \\
 \cmidrule{3-7}
 & \multirow{3}{*}{400} & 20\% & 26.7--57.8 & 133.8--163.4 & 0.019--0.025 & 31.2--37 \\
 &  & 40\% & 20.3--49.5 & 208.2--234.2 & 0.02--0.026 & 23--25.4 \\
 &  & 60\% & 15.8--45.5 & 287.1--303 & 0.022--0.028 & 15.6--18.1 \\
 \cmidrule{3-7}
 & \multirow{3}{*}{600} & 20\% & 40--83.2 & --- & 0.018--0.021 & 34.1--37 \\
 &  & 40\% & 30--74.3 & --- & 0.02--0.027 & 27.1--31 \\
 &  & 60\% & 23--68.1 & --- & 0.02--0.026 & 18.8--20.7 \\
\bottomrule
\end{tabular*}
\end{table}

\end{document}